%% file: main.tex
\newif\ifarxiv
\arxivtrue          % arXiv version

\newif\ifdraft
\draftfalse          % true: show the coloured edit marks (\GR, \AL, \Added)

\input{preamble_common}
\ifarxiv
  \input{preamble_arxiv}
\else
  \input{preamble_journal}
\fi

\begin{document}

\def\spacingset#1{\renewcommand{\baselinestretch}%
{#1}\small\normalsize} \spacingset{1}

\if1\anon
{
  \title{\bf Papillon: pruning dynamic programming for univariate changepoint detection by comparing means}
  \author{
   Gaetano Romano \thanks{Arnaud Liehrmann and Gaetano Romano contributed equally.} \thanks{The authors gratefully acknowledge funding from EPSRC (grants EP/Z531327/1 and EP/Y028783/1), the European Union (ERC, PROMISE, 101087830) and an Explorae grant; IPS2 benefits from the support of Saclay Plant Sciences-SPS (ANR-17-EUR-0007). Views and opinions expressed are however those of the author(s) only and do not necessarily reflect those of the European Union or the European Research Council. Neither the European Union nor the granting authority can be held responsible for them. For the purpose of open access, a CC-BY public copyright licence has been applied by the authors to the present document and will be applied to all subsequent versions up to the Author Accepted Manuscript arising from this submission.} \\
   School of Mathematical Sciences, Lancaster University, Lancaster, UK \\
   and \\
  Arnaud Liehrmann  \footnotemark[1] \footnotemark[2] %\thanks{     The work of A. Liehrmann has been supported by the European Union (ERC, PROMISE, 101087830). Views and opinions expressed are however those of the author(s) only and do not necessarily reflect those of the European Union or the European Research Council. Neither the European Union nor the granting authority can be held responsible for them. For the purpose of open access, a CC-BY public copyright licence has been applied by the authors to the present document and will be applied to all subsequent versions up to the Author Accepted Manuscript arising from this submission.} \hspace{.2cm}
  \\
    Department of Computational, Quantitative, and Synthetic Biology (CQSB), \\UMR 7238 IBPS, Sorbonne Université, CNRS, Paris, 75005, France \\
    and \\
   Paul Fearnhead\footnotemark[2] \\
   School of Mathematical Sciences, Lancaster University, Lancaster, UK\\
   and \\
   Guillem Rigaill \thanks{Correspondence should be addressed to G. Rigaill} \footnotemark[2] % \thanks{The work of G. Rigaill has been supported by an Explorae grant. IPS2 benefits from the support of Saclay Plant Sciences-SPS (ANR-17-EUR-0007).} 
   \\
   Université Paris-Saclay, AgroParisTech, INRAE, UMR MIA Paris-Saclay, \\ 91120, Palaiseau, France,  and Université Paris-Saclay, CNRS, INRAE, \\ Univ Evry, Institute of Plant Sciences Paris-Saclay (IPS2)\\
   }
  \maketitle
} \fi

\if0\anon
{
  \bigskip
  \bigskip
  \bigskip
  \begin{center}
    {\LARGE\bf Title}
\end{center}
  \medskip
} \fi

\bigskip
\begin{abstract}
% The text of your abstract. 184 < 200 or fewer words
We consider detecting changepoints by minimising a penalised cost function. Dynamic programming algorithms exactly minimise such cost functions, but in their basic form, they have quadratic computational cost in the data length. Two families of pruning rules reduce this cost. Inequality-based pruning (as in PELT) is easy to implement, but effective only when changes are frequent. 
Functional pruning (as in pDPA or FPOP) is effective even when changes are infrequent, but is complex to implement. We introduce \texttt{papillon}, which implements a geometric pruning rule for univariate exponential-family models that is easy to implement and efficient even when changes are infrequent. Geometrically, a candidate is discarded as soon as its point on a cumulative-sum path falls strictly inside the convex hull of that path. This can be implemented by comparing segment means, and we show it is easy to adapt to new models, such as detecting collective anomalies or performing spike inference. We implemented \texttt{papillon} in pure C, with R and Python wrappers. In simulations with up to $10^8$ observations, it returns the same segmentation as other exact methods, is orders of magnitude faster than PELT when changes are few, faster than FPOP, and comparable to DUST.
\end{abstract}

\noindent%
{\it Keywords:} Convex-hull, Exponential family, Optimal partitioning, Pruning, Segment neighbourhood, Spike inference % 3 to 6 keywords, that do not appear in the title
\vfill

\newpage
\spacingset{1.8} % DON'T change the spacing!

% =====================================================================
\section{Introduction}\label{sec:intro}
% =====================================================================

Changepoint detection is an important problem across many applications such as bioinformatics \cite[]{picard2005statistical,liehrmann2023diffsegr}, climate records \cite[]{Reeves:2007}, oceanography \cite[]{Killick:2010} and finance \cite[]{Kim:2012}. We focus on the challenging problem of detecting multiple changes in a univariate data stream. There are many approaches to this problem, though they mainly fall into two classes \cite[see][for detailed overviews of this area]{truong2020review,fearnhead2024multiple}. One class involves constructing an approach to detect a single change and then implementing this recursively to find multiple changes. Such approaches include binary segmentation and its variants, such as wild binary segmentation \cite[]{fryzlewicz2014wild} and seeded binary segmentation \cite[]{kovacs2023seeded}, as well as MOSUM-based methods \cite[]{eichinger2018mosum,meier2021mosum}. The second class involves maximising a penalised likelihood or, equivalently, minimising a penalised cost over segmentations. Such methods are natural from a modelling perspective and have the benefit of jointly optimising over the number and position of the changepoints to find the best segmentation, rather than fitting changepoints one at a time. In fact, binary segmentation procedures can often be viewed as a greedy algorithm for minimising a penalised cost \cite[]{fearnhead2020relating} which can find sub-optimal segmentations under that criterion \cite[see, for example,][]{killick2012}. Minimising a penalised cost has been shown to achieve state-of-the-art performance in many applications \cite[]{lai2005comparative,hocking2013learning,liehrmann_increased_2021,fisch2022capa}.

This paper focuses on penalised cost methods, where we are detecting a change in the univariate parameter of a model in the exponential family. Optimising the cost for such a model is a classical problem whose exact solution by dynamic programming goes back to the early days of the field \citep{fisher1958, bellman1961}.  Two formulations are standard: fixing the number of segments, solved by the Segment Neighbourhood algorithm \citep{auger1989}, or penalising each change, solved by Optimal Partitioning \citep[OP,][]{jackson2005}. Both are exact and generic. In both cases, the idea is to iterate over data points in order, and optimise over the location of the most recent changepoint. However, this results in a computational cost that is quadratic in the number of data points $n$, which rules them out in many applications, such as genomics or for analysing high-frequency sensor or telemetry data, where there are long signals.

As a result, there has been substantial recent work on speeding up these algorithms using \emph{pruning}: discarding, as early as possible, candidate positions for the last change that can never be optimal again. To date, there have been two main approaches to pruning. The first is \emph{inequality pruning}, used by PELT \citep{killick2012}, which compares optimal \emph{costs}. It is generic and needs only a few lines of code, but it only prunes efficiently when the number of changes grows with $n$. When there is a fixed number of changes, its cost remains quadratic. The other is \emph{functional pruning}, used by pDPA \citep{rigaill2015}, FPOP   \citep{maidstone2017}, or gfpop \citep{runge2023gfpop}. These approaches compare cost \emph{functions} of the segment parameter. They prune efficiently even when there are no or few changes, but they require storing and updating piecewise functions, typically with root finding, which makes it substantially harder to implement and to extend to new losses. More recently, DUST \citep{runge2025dust} avoids storing these functions: it writes the functional pruning condition as a constrained optimisation problem and checks its Lagrangian dual at a well-chosen value of the dual variable. It is exact and applies to parametric models of any dimension. However, it prunes less than FPOP (see Figure~\ref{fig:runtime}, bottom left), and the dual function and its domain have to be derived with care for each cost, which makes it hard to extend to new models.

This paper introduces a new approach to pruning that combines the simplicity of inequality pruning with the efficiency of functional pruning. It is motivated by a geometric type of pruning that has recently been proposed \cite[]{romano2023focus,ward2024constant,pishchagina2026online} for univariate and multivariate online changepoint detection. These papers show that for the whole exponential family and for a single changepoint, the change maximising the likelihood is on the hull of the cumulative sum of the data: $(t, \sum_{i=1}^t y_i)$ for $t$ going from $0$ to $n.$ Changepoints that are strictly inside the hull can safely be discarded as they will never be optimal. In an online setting for univariate data, this reduces the expected complexity at step $t$ from $O(t)$, considering all possible changepoints, to $\mathcal{O}(\log(t))$ considering only the points on the hull. This is because, assuming the $y_i$ are i.i.d. with a continuous distribution, the expected number of points on the hull at time $t$ is of order $\log(t)$ \cite[]{andersen1953fluctuations}.

We present a new algorithm, \texttt{papillon}, which uses this fact to produce a new, simple pruning rule. 
For each candidate changepoint, \texttt{papillon}  stores two numbers, the smallest and largest mean of a segment ending at that candidate, and discards the candidate once the mean of the data since then has crossed both. The pruning rule can be viewed as observing the trace of the cumulative sum of the data and discarding a candidate changepoint once this trace goes above and below two straight lines (see Figure \ref{fig:butterfly} below). The pair of lines makes a butterfly shape, which is the basis of the algorithm's name. 

The simplicity of \texttt{papillon} leads to simple code, with the core of the algorithm requiring fewer than 100 lines of C code and relying only on elementary operations. As a result, we believe that the mathematical properties and computational behaviour of \texttt{papillon}  can be understood, verified, and extended by non-specialists. Applying the pruning to a new model only requires showing that, for detecting a single changepoint, the optimal changepoint location under the penalised cost is on the convex hull of the random walk of the data. If this is the case, then adapting the code to this new model only requires updating the cost functions, while the pruning is unchanged. This makes \texttt{papillon} simpler to extend to new problem settings than FPOP and DUST, which instead require ad hoc implementations. To demonstrate this, we extend \texttt{papillon} to two new models: a model for detecting point and collective anomalies \cite[]{fisch2022capa}, essentially extending their algorithm to the whole exponential family; and a model for detecting spikes \cite[]{jewell2020fast}. Since new models are quick to write and fast to run, practitioners can explore and compare several modelling options on new data, rather than being restricted to the few models for which an efficient implementation is available. Finally, \texttt{papillon}'s compactness also makes debugging and long-term maintenance straightforward.

Due to its better pruning, \texttt{papillon} can be orders of magnitude faster than PELT. Whilst \texttt{papillon} does not prune as much as functional pruning does, it has a simpler rule for detecting when a candidate can be pruned, and we show empirically (Section~\ref{sec:simu}) that it is often faster than functional pruning algorithms such as FPOP and that its runtimes are comparable to those of the duality pruning of DUST. For instance, for a change in mean of Gaussian data with four segments, regardless of the length $n$ of the data, PELT keeps most past positions as candidates and its runtime grows quadratically: at $n = 10^5$ it takes $7$ seconds on average, against $0.03$ seconds for \texttt{papillon}. By contrast, the runtimes of \texttt{papillon}, DUST and FPOP grow linearly with $n$: at $n = 10^8$, \texttt{papillon} takes $39$ seconds on average, against $40$ seconds for DUST and $54$ seconds for FPOP. \texttt{papillon} is as fast as DUST for this Gaussian loss, and faster for the Poisson, Bernoulli and Gamma losses. For non-Gaussian models where functional pruning requires numerical root finding, \texttt{papillon} can be more than an order of magnitude faster than traditional functional pruning (as in gfpop): for the Poisson loss with $n = 10^6$ observations, gfpop \citep{runge2023gfpop} 
takes $9$ seconds on average, about $14$ times as long as \texttt{papillon}.

The paper is organised as follows. In the next section, we give background on dynamic programming algorithms to detect changes based on minimising a penalised cost, and pruning approaches to speed up these algorithms. We then introduce in Section \ref{sec:papillon} the \texttt{papillon} pruning rule and prove that it leads to an exact algorithm; dynamic programming using \texttt{papillon} will always find the optimal segmentation. Our presentation shows the property a model must have for \texttt{papillon} pruning to be applied, which makes it simple to extend, where appropriate, to new model settings. We then empirically compare the speed of \texttt{papillon} to that of other dynamic programming methods in Section~\ref{sec:simu}. All these algorithms are exact, and hence find the same optimum segmentation, but we show that \texttt{papillon} is orders of magnitude faster than PELT when changes are few, faster than FPOP and comparable to DUST.
In Section~\ref{sec:extensions}, we extend \texttt{papillon} to a change in mean with exponential decay and to the detection of collective and point anomalies. In Section~\ref{sec:application}, we apply \texttt{papillon} to three real-world applications demonstrating its use across a range of models.

% =====================================================================
\section{Penalised cost approaches for detecting changepoints}\label{sec:model}
% =====================================================================
\subsection{Penalised cost criterion}

Assume we observe data $y_1,\dots,y_n \in \R$. Changepoint detection involves splitting this data into contiguous segments such that the data are homogeneous within a segment but differ between segments.  A segmentation with $K$ changes can be denoted by a vector $0=\tau_0<\tau_1<\dots<\tau_K<\tau_{K+1}=n$. We will write $\yab{a}{b} = (y_a,\dots,y_b)$, so segment $k$ contains data $\yab{\tau_{k-1}+1}{\tau_k}$.

We will consider a parametric approach to changepoint detection, defined by a parametric loss function. We can view this loss function as the negative log-likelihood under an appropriate model for the data, though this framework is more general. Within a segment, the data are assumed to share a parameter $\mu$, with this parameter varying between segments. The form of loss and the associated parameter determine what feature of the data we are detecting changes in.

We will consider losses that are linear in the data, which encompasses losses coming from the negative log-likelihood of a univariate exponential family. More specifically, we assume that there are functions $\theta(\mu)$ and $A(\theta)$ such that the loss of $y_t$ with mean parameter $\mu$ can be written as
\begin{equation} \label{eq:loss}
  \gamma(y_t,\mu) = A(\theta(\mu)) - \theta(\mu)\, y_t,
\end{equation}
up to an additive constant that can depend on $y_t$. In terms of the criteria we will consider below, adding a potentially time-dependent constant to each loss function will not affect the estimated changepoints. A consequence of this form of loss function is that the loss of a segment of data $\yab{a}{b}$, which is just the sum of individual data losses, $\sum_{t=a}^b \gamma(y_t,\mu)$, will depend on the data only through its sum
$S_b - S_{a-1}$ and length $b-a+1$, where $S_t = \sum_{s\le t} y_s$ (with $S_0 = 0$).

Our class of loss functions includes many common choices. For example, it includes minus the log-likelihood of Gaussian data with known variance, $\gamma(y,\mu) = (y-\mu)^2$; Poisson data, $\gamma(y,\mu) = \mu - y\log\mu$;  Negative binomial with known dispersion $\phi$, $\gamma(y,\mu) = (y+\phi)\log(\mu+\phi) - y\log\mu$; and exponential data, $\gamma(y,\mu)=\log\mu+y/\mu$, amongst others. In some situations we can use the loss after transforming the data. For example if we have data $x_1,\ldots,x_n$ which we model as Gaussian with mean 0 and wish to detect changes in variance, then we can set $y_t=x_t^2$ and use the loss $\gamma(y,\mu)=\log \mu + y/\mu$.

As mentioned above, to obtain a segment cost we can just sum over the losses of each data point within the segment. We will consider a generalisation of this where we also allow for an additional term $\Omega(\mu)$ per segment. This can be viewed as a regulariser, or under a Bayesian paradigm as a (negative log) prior on $\mu$. Examples include ridge regularisation $\Omega(\mu)=\lambda(\mu-\mu_0)^2$ which shrinks segment means towards a reference level $\mu_0$; the lasso penalty
$\Omega(\mu)=\lambda|\mu-\mu_0|$, which sets short or weak segments exactly to the reference level; or box constraints $\Omega(\mu) = 0$ on $[\mu_{\min},\mu_{\max}]$ and
$+\infty$ outside \citep[as for positivity constraints, see][]{runge2023gfpop}. The cost of a segment is then
\begin{equation}\label{eq:segcost}
  \Cost(\yab{a}{b}) = \min_{\mu} \Big\{ \sum_{t=a}^{b} \gamma(y_t,\mu) + \Omega(\mu) \Big\}.
\end{equation}

Finally, we can define the cost of a segmentation. This is just the sum of the costs for each segment in the segmentation plus a penalty term that is linear in the number of changepoints. Formally, if we have a penalty $\beta>0$ per change then the penalised cost for a segmentation  with $K$ changepoints $\tau_{1:K}$ is
\[
\sum_{k=1}^{K+1} \Cost(\yab{\tau_{k-1}+1}{\tau_k}) + \beta K,
\]
where, remember, we are using the convention that $\tau_0=0$ and $\tau_{K+1}=n$. We then estimate the number and location of the changepoints by solving
\begin{equation}\label{eq:penalised}
  F(n) = \min_{K,\,\tau_{1:K}} \sum_{k=1}^{K+1} \Cost(\yab{\tau_{k-1}+1}{\tau_k}) + \beta K,
\end{equation}
with the estimates being the values of $K$ and $\tau_{1:K}$ that produce this minimum.

Throughout, we assume that the penalty dominates the regularisation term in the sense that
\begin{equation}\label{eq:beta-omega}
  \beta + \min_\mu \Omega(\mu) > 0 .
\end{equation}
This holds trivially when $\Omega \ge 0$, as for the ridge, lasso and box
constraints above. It is not a restriction in practice: adding a constant $c$ to $\Omega$ adds $c(K+1)$ to the cost of a segmentation with $K$ changes, so it amounts to replacing $\beta$ by $\beta + c$.

In the following, we focus on how to efficiently solve this minimisation problem. When implementing this approach, the choice of $\beta$ is important and affects the number of changepoints that are detected, with larger $\beta$ leading to fewer changepoints. Here, we will assume $\beta$ is given.
Choosing $\beta$ is a statistical question outside our scope; standard choices are BIC-type penalties \cite[see][for further discussion]{fearnhead2020relating}, whilst the CROPS algorithm  \citep{haynes2017crops} allows one to efficiently explore a range of penalties.

\subsection{Minimising the penalised cost criterion}\label{sec:minimization}

Searching all possible segmentations to solve \eqref{eq:penalised} is computationally prohibitive as there are $2^{n-1}$ ways of segmenting data of length $n$. However, we can solve \eqref{eq:penalised} efficiently using dynamic programming. This type of approach dates back to \citet{fisher1958}, where ordered data were partitioned into homogeneous groups by an exhaustive recursive search, and \citet{bellman1961,bellman1969curve} where the approximation of a curve by line segments was solved using a dynamic program. Specific dynamic programming algorithms for detecting changepoints date back to the Segment Neighbourhood algorithm of \citet{auger1989} which can find the best segmentation with a fixed number, $K$, of changepoints with a cost that is $O(Kn^2)$. The Optimal Partitioning algorithm \cite[]{jackson2005}, in contrast, solves \eqref{eq:penalised} with a computational cost that is $O(n^2)$.

Our work builds on the Optimal Partitioning algorithm, which we will now describe. Let $F(t)$ be the optimal penalised cost of segmenting $\yab{1}{t}$. Optimal Partitioning derives a recursion for $F(t)$. By conditioning on the position
$\tau$ of the last change, and using the fact that the penalised cost is segment additive, we get
\begin{equation}\label{eq:op}
  F(t) = \min_{0 \le \tau < t} \big\{ F(\tau) + \Cost(\yab{\tau+1}{t}) + \beta \big\},
  \qquad F(0) = -\beta .
\end{equation}
This recursion can then be solved for $F(t)$ for $t=1,\ldots,n$. At each step, $t$, we can also store the arg min of the right-hand side, $\tau^*_t$ say. Each $\tau^*_t$ can be interpreted as the optimal location of the most recent changepoint prior to time $t$. Given these values, we can obtain the optimal segmentation by recursing backward in time, with the last changepoint being $\tau^*_n$, the penultimate one $\tau^*_t$ with $t=\tau^*_n$, and so on.

The computational cost of Optimal Partitioning can still be prohibitive if $n$ is large. This has led to improvements that introduce pruning ideas into the dynamic program. Informally, a pruned dynamic program that optimises equation \eqref{eq:op} 
will store and  update a set of candidate changepoints $\mathcal{R}$ so that at each iteration it only minimises \eqref{eq:op} for $\tau\in\mathcal{R}$.
More precisely, for each $t$
\begin{enumerate}
    \item it computes $F(t)$ and its arg minimiser: the last changepoint in $\mathcal{R}$ minimising $F(t)$;
    \item it prunes the current set of changes $\mathcal{R}$; and
    \item it adds $t$ to the list of possible changes.
\end{enumerate}
Algorithm~\ref{alg:generic} details this approach.

Assuming no pruning, each cost $\Cost(\yab{\tau+1}{t})$ needed for the update \eqref{eq:op} can be computed in $O(1)$ using cumulative sums. Since step $t$ requires minimising over $t$ candidate values of $\tau$, the total cost is $\sum_{t=1}^{n} t = O(n^2)$, which recovers the complexity of the OP algorithm of \cite{jackson2005}. By using pruning, the cost at iteration $t$ can be reduced from $t$ to the size of $\mathcal{R}$.

\begin{algorithm}[ht]
\caption{Generic pruned dynamic programming}\label{alg:generic}
\begin{algorithmic}[1]
\State $F(0) \gets -\beta$; \quad $\mathcal{R} \gets \{0\}$ \Comment{set of candidates}
\For{$t = 1,\dots,n$}
  \State $F(t) \gets \min_{\tau\in\mathcal{R}} \{F(\tau) + \Cost(\yab{\tau+1}{t}) + \beta\}$
  \State $\tau^*(t) \gets \arg\min_{\tau\in\mathcal{R}} \{\cdots\}$
  \State $\mathcal{R} \gets \textsc{Prune}(\mathcal{R}, t)$ \Comment{OP: do nothing}
  \State $\mathcal{R} \gets \mathcal{R}\cup\{t\}$ \Comment{with \textsc{Init}$(t)$ if the rule needs it}
\EndFor
\State \Return backtrack$(\tau^*)$ from $n$
\end{algorithmic}
\end{algorithm}

Table \ref{tab:exOP} gives a 6-point example with a single change after $t=3$, using the Gaussian cost $\mathcal{C}(y_{s+1:t}) = \sum_{i=s+1}^{t}(y_i-\bar y_{s+1:t})^2$ and $\beta = 3$.
Backtracking from $n=6$ gives $\tau^*(6) = 3$, then $\tau^*(3) = 0$. So there is one change at $\tau = 3$, with segments $y_{1:3}$ and $y_{4:6}$. The optimal value is $F(6) = 3.387$: the two residual sums of squares, $0.207 + 0.180$, plus $\beta$ for the single change.

\begin{table}[t]
\centering
\caption{Optimal partitioning on $y = (0.2, -0.4, 0.1, 2.1, 1.8, 2.4)$,
Gaussian cost $\Cost(\yab{s+1}{t}) = \sum_{i=s+1}^{t} (y_i - \bar y_{s+1:t})^2$, $\beta = 3$, $F(0) = -3$.
Entry $(t, \tau)$: $F(\tau) + \Cost(\yab{\tau+1}{t}) + \beta$; its minimum over $\tau$ (in bold) is $F(t)$,
reached at $\tau^*(t)$.}
\label{tab:op-example}
\begin{tabular}{rr|rrrrrr|rc}
\hline
$t$ & $y_t$ & $\tau=0$ & $\tau=1$ & $\tau=2$ & $\tau=3$ & $\tau=4$ & $\tau=5$ & $F(t)$ & $\tau^*(t)$ \\
\hline
1 &  0.2 & \textbf{0.000} &       &       &                &       &       & 0.000 & 0 \\
2 & -0.4 & \textbf{0.180} & 3.000 &       &                &       &       & 0.180 & 0 \\
3 &  0.1 & \textbf{0.207} & 3.125 & 3.180 &                &       &       & 0.207 & 0 \\
4 &  2.1 & 3.620 & 6.500 & 5.180 & \textbf{3.207} &       &       & 3.207 & 3 \\
5 &  1.8 & 4.972 & 7.580 & 5.507 & \textbf{3.252} & 6.207 &       & 3.252 & 3 \\
6 &  2.4 & 7.213 & 9.380 & 6.360 & \textbf{3.387} & 6.387 & 6.252 & 3.387 & 3 \\
\hline
\end{tabular}\label{tab:exOP}
\end{table}

% =====================================================================
\subsection{Inequality pruning: PELT}\label{sec:pelt}
% =====================================================================

The most generic pruning approach is PELT \citep{killick2012}. This is based on the observation that, for costs such that
$\Cost(\yab{a}{b}) + \Cost(\yab{b+1}{c}) \le \Cost(\yab{a}{c})$ (true for
\eqref{eq:segcost} with $\Omega\equiv 0$), a candidate $\tau$ satisfying
\begin{equation}\label{eq:pelt}
  F(\tau) + \Cost(\yab{\tau+1}{t}) > F(t)
\end{equation}
can never be the last change of an optimal segmentation at any later time. The rule is a single comparison of optimal costs which can be carried out at each iteration, with all candidates that satisfy \eqref{eq:pelt} being pruned. This pruning approach is simple to implement (see Algorithm~\ref{alg:pelt}). When $\Omega \neq 0$, we show in Appendix \ref{app:pelt-reg} that PELT remains valid if the cost of the last segment is computed without the regularisation term.

\begin{algorithm}[ht]
\caption{\textsc{Prune} for PELT}\label{alg:pelt}
\begin{algorithmic}[1]
\Function{Prune}{$\mathcal{R}, t$}
  \State \Return $\{\tau\in\mathcal{R} : F(\tau) + \tilde{\mathcal C}(\yab{\tau+1}{t}) \le F(t)\}$ \Comment{where $\tilde{\mathcal C} = {\mathcal C}$ if $\Omega = 0$ (Appendix \ref{app:pelt-reg})}
\EndFunction
\end{algorithmic}
\end{algorithm}

\cite{killick2012} show that if we have data where the number of changepoints increases linearly with $n$, then PELT can reduce the expected computational cost of solving \eqref{eq:penalised} from $O(n^2)$ to $O(n)$. Essentially, PELT enables candidate changepoints sufficiently prior to the most recent actual changepoint to be pruned. However, the probability of pruning a candidate changepoint that is more recent than the most recent true change remains low \cite[see for example][]{maidstone2017}. Thus, for data with few changes, PELT's computational cost can still be prohibitive. For example, in simulation studies where the number of changes is held fixed, the computational cost of PELT is empirically $O(n^2)$ \cite[]{liehrmann2025ms}.

% =====================================================================
\subsection{Functional pruning}
\label{sec:fpop}
% =====================================================================

\cite{rigaill2015} and \cite{maidstone2017} introduce an alternative approach to pruning \cite[see also][for similar ideas, albeit formalised differently]{johnson2013dynamic}, that can prune effectively even if there are few or no changes in the data. This has been termed functional pruning. Functional pruning keeps the parameter of the last segment free and defines, for each
candidate $\tau$,
\begin{equation}
  q_t^\tau(\mu) = F(\tau) + \beta + \sum_{s=\tau+1}^{t}\gamma(y_s,\mu) + \Omega(\mu).
\end{equation}
Then $F(t)$ is obtained as $\min_{\tau}\min_\mu q_t^\tau(\mu)$, and $\tau$ can be discarded as soon as
the set $\{\mu : q_t^\tau(\mu) \le \min_{\tau'} q_t^{\tau'}(\mu)\}$ on which it is optimal
is empty: this set can only shrink with $t$ \citep{rigaill2015, maidstone2017}.

Functional pruning always prunes more than inequality pruning
\citep{maidstone2017, pishchagina2024geomfpop} and empirically keeps $O(\log n)$ candidates on average in the absence of any true change. However, the price is implementation: one has to store and update, for each candidate, an interval (or union of intervals) of $\mu$ for which that corresponding $q_t^{\tau}(\mu)$ is optimal. At each iteration, this requires updating the lower envelope of whichever loss function is being used. For non-Gaussian loss functions, this generally requires numerical root finding. Moreover, each new loss requires new code. This observation motivated generic frameworks such as gfpop \citep{runge2023gfpop}.

\section{Papillon}\label{sec:papillon}

Papillon introduces a new pruning rule, which has the benefit of simplicity and generality, like the PELT rule of Section \ref{sec:pelt}, but is able to prune more than PELT. Whilst it does not prune as much as functional pruning approaches, its simplicity means that it is often faster than those approaches (see Section~\ref{sec:simu}), and it is simple to adapt to different loss functions. It is based on pruning rules that have been developed for online changepoint detection.

Simple functional pruning ideas have been developed for online changepoint detection, starting with the work of \cite{romano2023focus}. In this setting, we want to detect whether a changepoint occurred before the current time $t$, which corresponds to comparing a model with no changes to one with one change. This is equivalent to solving (\ref{eq:penalised}) but under the constraint of having at most one change $\tau$,

\begin{equation}\label{eq:one}
  \min_{\tau} \left\{ \Cost(\yab{1}{\tau}) + \Cost(\yab{\tau+1}{n}) \right\}.
\end{equation}

\citet{romano2023focus} showed that for Gaussian data the candidates kept by functional pruning are the vertices of the convex hull of the cumulative-sum path, an observation extended to exponential families by \citet{ward2024constant} and to multivariate data by \citet{pishchagina2026online}.

\subsection{The \texttt{papillon} pruning rule}
The \texttt{papillon} algorithm extends this pruning rule for the at most one changepoint setting to give an efficient pruning rule for the multiple changepoint problem \eqref{eq:penalised} that we are considering. To be specific, define the cumulative sum of the data as $S_k=\sum_{t=1}^k y_t$ with $S_0=0$, let $P_k = (k, S_k)$ be the points of the corresponding cumulative-sum path and 
\begin{equation} \label{eq:tauhatn}
\hat{\tau}_n = \arg \min_{\tau \in \{0, \ldots, n\}} \left\{ \Cost(\yab{1}{\tau}) + \Cost(\yab{\tau+1}{n}) \right\}.
\end{equation}

Here $\tau$ ranges from $0$ to $n$ with the convention $\Cost(\yab{1}{0})=\Cost(\yab{n+1}{n}) = \min_\mu{\Omega(\mu)}.$ 
We have the following result.

\begin{lemma}\label{lemma:pischagina}
For segment costs of the form \eqref{eq:segcost}, if $P_\tau$ lies
strictly inside the convex hull of $\{P_0,\dots,P_n\}$, there is
$\tau' \in \{0,\dots,n\}$, $\tau' \neq \tau$, with
$$\mathcal C(y_{1:\tau'}) + \mathcal C(y_{\tau'+1:n}) \le
 \mathcal C(y_{1:\tau}) + \mathcal C(y_{\tau+1:n}),$$
 the inequality being strict unless the optimal split at $\tau$ fits the same natural parameter on both sides, i.e.~$\theta(\hat\mu_1) = \theta(\hat\mu_2)$, in which case $\tau' \in \{0, n\}$.
In particular, at least
one minimiser of \eqref{eq:tauhatn} lies on the hull, and a split strictly inside
the hull is never the unique minimiser.
 \end{lemma}

Theorem 5  of \cite{pishchagina2026online} proves this result for the case $\Omega(\mu)=0$. Extending it to the case $\Omega(\mu) \neq 0$ follows, because when comparing any two changepoints for a fixed parameter value, these $\Omega$ terms cancel out. For completeness, we provide a proof in Appendix \ref{app:proof-lemma1}. One can show that the edge case, $\theta(\hat\mu_1) = \theta(\hat\mu_2)$, can only produce a tie when $\Omega$ is not
differentiable at $\hat\mu_1$ (e.g.\ the lasso at $\mu_0$, or a box constraint at
its boundary); for $\Omega \equiv 0$ or a smooth prior such as the ridge, the
inequality is always strict.

From this we derive the \texttt{papillon} pruning rule (proved in Appendix \ref{app:thm1}).

\begin{theorem}\label{thm:pruning}
Define $S_0=0$, $S_k=\sum_{t=1}^k y_t$ and $P_k = (k, S_k)$. Assume the cost satisfies Lemma \ref{lemma:pischagina} and Equation \eqref{eq:beta-omega}.
Further, let $\taustartau$ be the optimal location of the most recent changepoint prior to $\tau$ under the penalised cost criterion:
\[
\taustartau =\arg\min_{0 \leq k < \tau} \left[F(k)+\beta+\Cost(\yab{k+1}{\tau}) \right].
\]
If for some $t>\tau$, $P_\tau$ is strictly inside the convex hull of $\{P_{\taustartau},\ldots,P_{t}\}$, then $\tau$ can never be the optimal location of the most recent changepoint prior to $T$ for any $T\geq t$.
\end{theorem}

\begin{figure}[ht]
\centering
\input{fig_hull}
\caption{The convex hull of $\{P_{\tau^*_{\tau}}, \ldots, P_t\}$. Points on the hull (blue) may still be the optimal location of the most recent changepoint. By Theorem~\ref{thm:pruning}, points strictly inside the hull (white) can never be optimal for any $T \ge t$, and can be pruned.}
\label{fig:hull}
\end{figure}
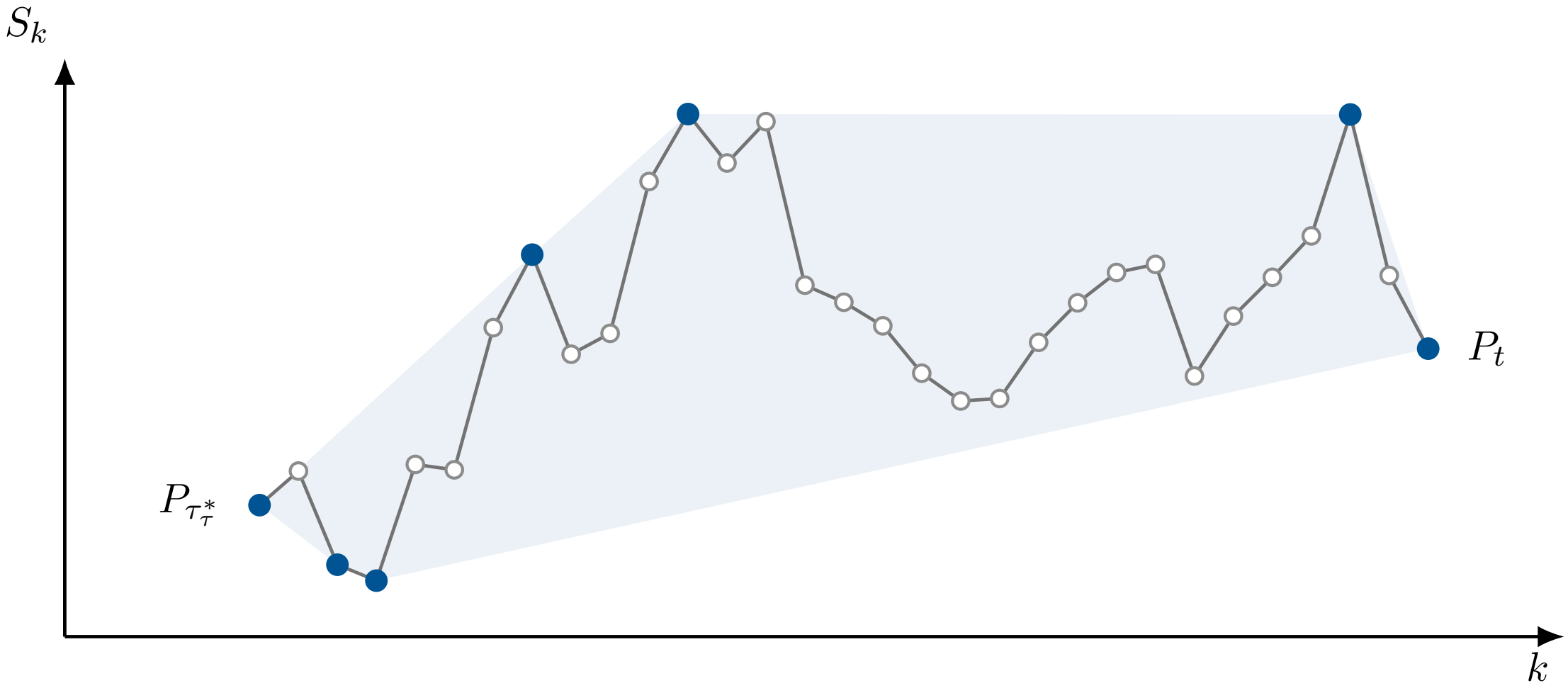

\subsection{Implementation of \texttt{papillon}}
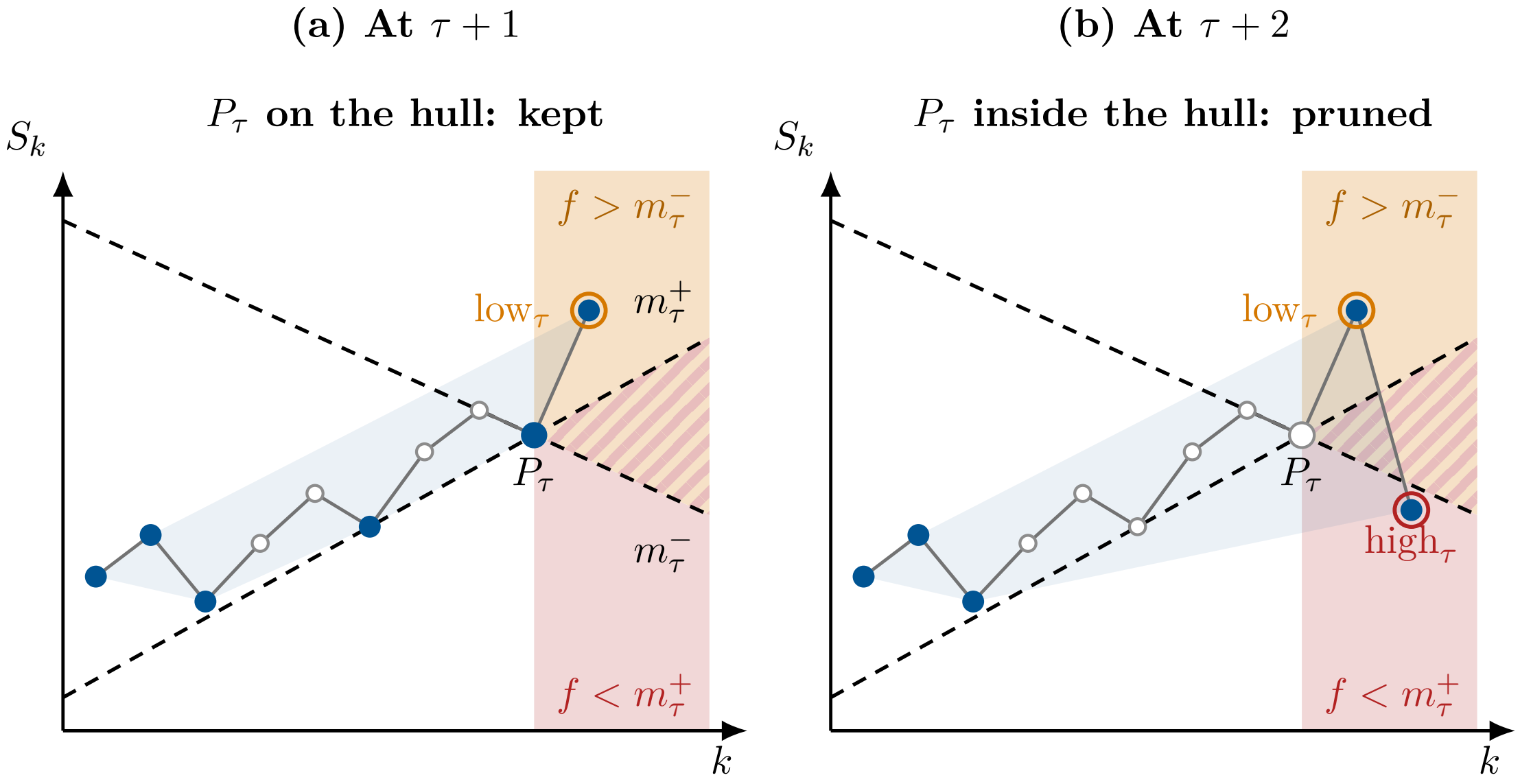
\begin{figure}[ht]
\centering
\input{fig_butterfly_flags}
\caption{The butterfly of $\tau$ (dashed lines through $P_\tau$ with slopes $m^-_\tau$ and $m^+_\tau$) and the convex hull of the points shown (blue). Right of $P_\tau$, a new point sets $\texttt{low}_\tau$ in the orange region ($f > m^-_\tau$), $\texttt{high}_\tau$ in the red region ($f < m^+_\tau$), and both in the striped wing. Rings mark the step at which each flag becomes true. (a) At $\tau+1$, the new point $P_{\tau+1}$ falls in the orange region: $\texttt{low}_\tau$ is set, so $P_\tau$ lies below a chord and is no longer on the upper hull, but it is still on the lower hull. (b) At $\tau+2$, with the same points as in (a), the new point $P_{\tau+2}$ falls in the red region: $\texttt{high}_\tau$ is set, and $P_\tau$ is strictly inside the hull. Since $m^-_\tau \le m^+_\tau$, at least one flag is true from $\tau+1$ on.}
\label{fig:butterfly}
\end{figure}

Papillon implements a simple online recursion to check whether each time-point, $\tau$, can be pruned according to Theorem \ref{thm:pruning}. We will describe this for a single time $\tau$. The candidate $\tau$ first gets considered at step $\tau$ of the dynamic programming recursion. Its optimal predecessor $\taustartau$ is already known from the output of the recursion \eqref{eq:op}. We compute the extreme means of the segments
ending at $\tau$ and starting after $\taustartau$:
\begin{equation}\label{eq:butterfly}
  m^-_\tau = \min_{k \in \mathcal{R}, \taustartau \leq k < \tau} \bary{k+1}{\tau}, \qquad
  m^+_\tau = \max_{k \in \mathcal{R}, \taustartau \leq k < \tau} \bary{k+1}{\tau}.
\end{equation}
The two lines through $P_\tau$ with slopes $m^-_\tau$ and $m^+_\tau$ form a bow tie, or butterfly, around $P_\tau$: by construction, the past path from $P_{\tau^*}$ to $P_\tau$ lies within its left wing (see Figure \ref{fig:butterfly}). Note that $\taustartau \in  \mathcal{R}$ at this point: being optimal at time $\tau$, it is pruned neither by PELT nor, by Theorem \ref{thm:pruning}, by the \texttt{papillon} rule.

Evaluating \eqref{eq:butterfly} over all $k$ with $\tau^*_\tau \leq k < \tau$
would cost $O(\tau - \tau^*_\tau)$ per candidate, hence $O(n^2)$ overall when
there are few changes. In practice, that is why we compute the extreme means of a new candidate
$\tau$ only considering the candidates $k$ of $\mathcal{R}$ that survive the pruning step at time $\tau$.
This adds no pass over the data: the means $\bar y_{k+1:\tau}$ are the
forward means already computed for the candidates $k$ at time $\tau$.

This restriction preserves exactness. Indeed if  $P_\tau$ lies strictly inside the convex hull of $\{P_{k} : k \in \mathcal{R}_\tau, k \geq \taustartau\} \cup \{P_\tau, ..., P_t\},$ where $\mathcal{R}_\tau$ is
the variable $\mathcal{R}$ of Algorithm \ref{alg:generic} at the end of step $\tau$, it is also strictly inside the convex hull of the larger set
$\{P_{\tau^*_\tau}, \dots, P_{t}\}$, so $\tau$ can be pruned by
Theorem~\ref{thm:pruning}. 
This restriction can only reduce pruning, but the loss is limited: \texttt{papillon} still keeps at most 2 to 2.5 times as many candidates as FPOP (Section \ref{sec:simu}).

For the candidate $\tau$ we maintain two Boolean flags, initialised to false.
At each new time $t > \tau$, with forward mean $f = \bary{\tau+1}{t}$, we implement the following steps:
\begin{itemize}
  \item if $f < m^+_\tau$, set $\texttt{high}_\tau \gets$ true;
  \item if $f > m^-_\tau$, set $\texttt{low}_\tau \gets$ true;
  \item if $\texttt{high}_\tau$ and $\texttt{low}_\tau$, discard $\tau$.
\end{itemize}
Once either flag is true, it remains true for all future time steps.

The idea is that if at time $t$ $\texttt{high}_\tau$ (respectively $\texttt{low}_\tau$) is true, then this implies that $P_\tau$ is no longer on the lower (respectively upper) half of the convex hull of $\{P_{\taustartau},\ldots,P_t\}$. Once they are both true, it is no longer on the convex hull and can be removed. We formalise this in the following result:
\begin{theorem}\label{thm:highlow}
If at time $t$ $\texttt{high}_\tau$ and $\texttt{low}_\tau$ are true then $P_{\tau}$ is strictly inside the convex hull of $\{P_{\taustartau},\ldots,P_{t}\}$.
\end{theorem}

Figure \ref{fig:butterfly} provides a visual sketch of the proof. A formal proof is given in Appendix \ref{app:thm2}.

The resulting pruning algorithm for \texttt{papillon} is given in Algorithm \ref{alg:papillon}. The \texttt{papillon} function does not require operations on functions, unlike FPOP. Our implementation in pure C of the whole \texttt{papillon} algorithm is 75 lines of code compared to 40 for PELT. Importantly, for just 35 additional lines, we get a pruning approach that is almost as efficient as FPOP (see Figure~\ref{fig:runtime}, bottom left, where \texttt{papillon} keeps between two and two and a half times as many candidates as FPOP). 

\begin{algorithm}[ht!]
\caption{\textsc{Init} and \textsc{Prune} for \texttt{papillon}}\label{alg:papillon}
\begin{algorithmic}[1]
\Function{Init}{$\tau$} \Comment{called when $\tau$ enters $\mathcal{R}$}
  \State $\tau^* \gets \tau^*(\tau)$
  \State $m^-_\tau \gets \min_{k \in \mathcal{R}, \tau^* \leq k < \tau} (S_\tau - S_{k})/(\tau-k)$
  \State $m^+_\tau \gets \max_{k \in \mathcal{R}, \tau^* \leq k < \tau} (S_\tau - S_{k})/(\tau-k)$
  \State $\texttt{high}_\tau \gets \textbf{false}$; \quad $\texttt{low}_\tau \gets \textbf{false}$
\EndFunction
\Statex
\Function{Prune}{$\mathcal{R}, t$}
   \State $\mathcal{R} \gets \{\tau\in\mathcal{R} : F(\tau) + \tilde{\mathcal C}(\yab{\tau+1}{t}) \le F(t)\}$ \Comment{PELT's pruning, Appendix \ref{app:pelt-reg}}
  \For{$\tau \in \mathcal{R}$}
    \State $f \gets (S_t - S_\tau)/(t-\tau)$
    \If{$f < m^+_\tau$} $\texttt{high}_\tau \gets \textbf{true}$ \EndIf
    \If{$f > m^-_\tau$} $\texttt{low}_\tau \gets \textbf{true}$ \EndIf
    \If{$\texttt{high}_\tau \wedge \texttt{low}_\tau$} remove $\tau$ from $\mathcal{R}$ \EndIf
  \EndFor
  \State \Return $\mathcal{R}$
\EndFunction
\end{algorithmic}
\end{algorithm}

To implement \texttt{papillon} pruning, we need Lemma \ref{lemma:pischagina} to hold; this is the case under our exponential family assumption and priors described in Section \ref{sec:model}. Recall that a consequence of this form of loss, see (\ref{eq:loss}), is that it depends on the data only through its sum $S_b - S_{a-1}$ and length $b-a+1$, where $S_t = \sum_{s\le t} y_s$ (with $S_0 = 0$). 

The geometric pruning of \texttt{papillon} exploits the exact same quantity by comparing segment means computed as $(S_b - S_{a-1})/(b-a+1)$. Hence \texttt{papillon} pruning comes at almost no extra cost and prunes considerably more than PELT, especially when there is no change (see Figure~\ref{fig:runtime}).

We implemented \texttt{papillon} in C, wrapping it with R and Python. Details can be found in Appendix \ref{app:software}.

% =====================================================================
\section{Simulations}\label{sec:simu}
\begin{figure}[ht]
\centering
\includegraphics[width=\linewidth]{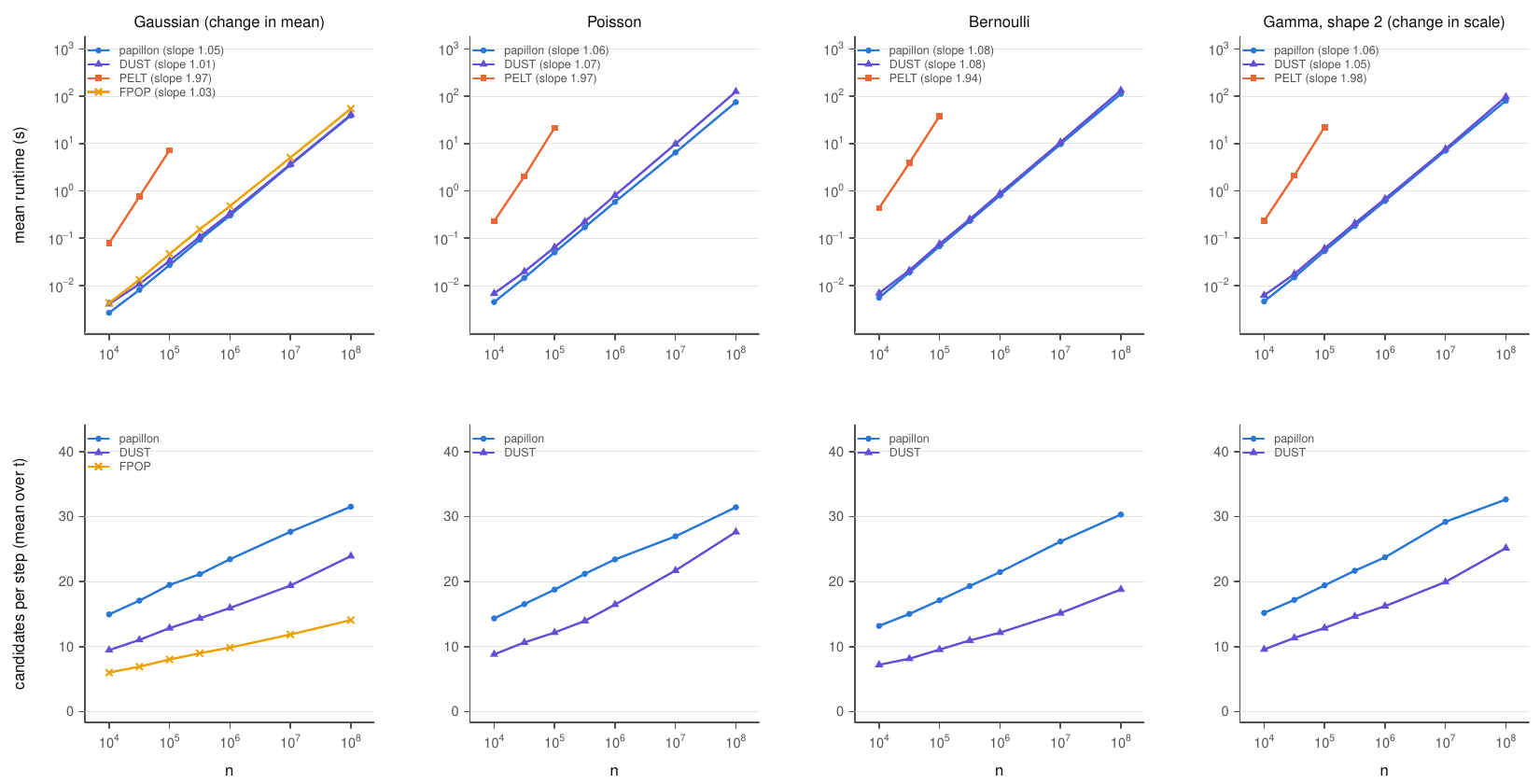}
\caption{Top row: runtime against $n$ (log--log) for four methods: \texttt{papillon}, DUST (duality pruning), FPOP (functional pruning) and PELT (inequality-based pruning). Legends give the empirical slopes, fitted on the means.
Bottom row: mean number of candidates per step (average over $t$, then over signals) against $n$, for \texttt{papillon}, DUST and FPOP. Note that FPOP is only available for Gaussian losses, and since PELT has considerably higher computational complexity, it is run only up to sequences of length $10^5$.}
\label{fig:runtime}
\end{figure}

% =====================================================================
We compare \texttt{papillon} with DUST (\texttt{dust::dust.1D}, R package \texttt{dust}~0.2.3,
scalar backend), FPOP (\texttt{fpopw::Fpop}, R package \texttt{fpopw}~1.1) and PELT (implemented in the same C library as \texttt{papillon}, from which it differs only in the pruning rule). All methods are timed on a single core, and all C/C++ code is recompiled from scratch with \texttt{-g -O2}. The approaches are run on simulated data for four losses: (i) Gaussian change in mean with unit variance (segment means $0, 3, -2, 1$), (ii) Poisson (rates $2, 6, 1, 4$), (iii) Bernoulli (probabilities
$0.1, 0.6, 0.3, 0.8$) and (iv) Gamma with known shape $2$ and a change in scale (scales
$1, 4, 0.5, 2$). The penalty is $\beta = k\log n$ with $k \sim \mathcal{U}(0.2, 10)$, drawn once for each signal and shared by all methods, so that every method solves the same penalised problem and hence returns the same segmentation. The length of the sequences $n$ ranges from $10^4$ to $10^8$, with $100$ signals per $n$ up to $10^6$ and $20$ signals at $n = 10^7$ and $n = 10^8$. 
The gfpop package is not shown in Figure \ref{fig:runtime};
it solves the same optimisation problem as DUST and \texttt{papillon}, but on these signals with $n = 10^6$ it takes $14$ times as long as \texttt{papillon} for the Poisson loss and $16$ times as long for the Gamma loss.
We run the four losses in parallel on an Intel Xeon (Skylake, 2.1\,GHz) virtual machine with 125\,GB of RAM (Ubuntu~24.04, R~4.6.1), with each loss pinned to an independent core. Under these settings, the study takes about $4$ hours in total.

The top row of Figure~\ref{fig:runtime} shows that \texttt{papillon}, DUST and FPOP all scale essentially linearly in $n$, with empirical slopes between $1.01$ and $1.08$, against between $1.94$ and $1.98$ for PELT. The runtimes of \texttt{papillon} and DUST are comparable. At $n = 10^8$, \texttt{papillon} is as fast as DUST for the Gaussian loss, and faster for the three losses involving logarithms (roughly $15\%$ less time for the Gamma and Bernoulli losses and $40\%$ less for the Poisson when compared with DUST). To explain this, we focus on the bottom row of Figure~\ref{fig:runtime}. This shows the mean number of candidates whose cost is evaluated at each step, averaged over $t$ and then over signals (PELT is omitted since it keeps $\mathcal{O}(n)$ candidates in between changes). For every method this number grows slowly with $n$, roughly logarithmically, and stays small: at $n = 10^8$, \texttt{papillon} evaluates between $30$ and $33$ candidates per step depending on the loss.
FPOP keeps the fewest candidates, DUST an intermediate number and \texttt{papillon} the most, yet \texttt{papillon} remains competitive in runtime. The reason is that papillon's pruning is cheap, compared to FPOP's and DUST's, adding only two comparisons per candidate whatever the loss. This is particularly evident on Poisson, Bernoulli and Gamma losses, where in order to prune DUST has to maximise for each candidate a function that involves logarithms, while \texttt{papillon} pruning is just a simple mean comparison regardless of the cost: at $n = 10^8$, each candidate costs \texttt{papillon} between half and two thirds as much as DUST, which more than makes up for the extra candidates. For the Gaussian loss, instead, DUST's test involves only simple arithmetic and each candidate costs \texttt{papillon} about $75\%$ as much as DUST, which just about makes up for the $32\%$ more candidates \texttt{papillon} keeps, so the two are about as fast.

% =====================================================================
\section{Model extensions}\label{sec:extensions}
% =====================================================================

The \texttt{papillon} rule only looks at the data through the means of segments, read as chord slopes of a cumulative-sum path. It therefore extends to any model in which, once the changes are fixed, each segment is fitted on its own and its parameter can still be read as a slope. This section describes the two extensions used in Section~\ref{sec:application}. The first is a change in mean with an exponential decay within segments, the model behind $\ell_0$ spike inference on calcium imaging data (Section~\ref{sec:calcium}). The second is the CAPA model of collective and point anomalies against a known baseline (Section~\ref{sec:kepler}).

\subsection{A minimum segment length}\label{sec:minseglen}
A minimum segment length $\ell$ can be imposed; we implemented this for CAPA and \texttt{papillon}. The idea is to insert a candidate $c$ only once it is admissible, at time $c+\ell-1$, and to set its bounds $m^-_c$ and $m^+_c$ based on earlier candidates that leave the previous segment at least $\ell$ points long. We do not provide a detailed formal proof here, but \texttt{papillon} pruning is valid because the geometrical argument also applies when considering a subset of the points. We tested our implementation against an Optimal Partitioning algorithm that implements a minimum segment length. On about $20\,000$ random Gaussian and Poisson configurations, \texttt{papillon} returned the same segmentation as Optimal Partitioning. 

% ---------------------------------------------------------------------
\subsection{Change in mean with exponential decay}\label{sec:decay}
% ---------------------------------------------------------------------

Consider the following model that is used for calcium imaging data (see Section~\ref{sec:calcium}). The data are a time series of fluorescence levels that indicate calcium concentration for a neuron. Times at which the neuron fires see a spike in the fluorescence level, and this level decays exponentially between spikes. Let $c_t$ denote the calcium concentration at time $t$, and $y_t$ the observed fluorescence. Then we can model such data as
\begin{equation}\label{eq:ar1-calcium}
  y_t = c_t + \varepsilon_t, \qquad c_t = \rho\, c_{t-1} + s_t, \qquad 0<\rho\le 1,
\end{equation}
where $\varepsilon_t \sim N(0, \sigma^2)$ and $s_t \neq 0$ at a spike and $s_t=0$ otherwise.  Between two spikes the mean decays by a factor $\rho$ at every step, so a stretch without spikes is one segment with a single free parameter, the concentration immediately after the spike, $c$. That is, for a segment between spikes at time $a$ and $b$, $\mu_s = c\,\rho^{\,s-a}$ for $s = a,\dots,b$. \citet{jewell2018exact} and \citet{jewell2020fast} estimate the process by solving
\begin{equation}\label{eq:l0-spike}
  \min_{c_1,\dots,c_n}\ \frac12\sum_{t=1}^n (y_t - c_t)^2
  + \lambda \sum_{t=2}^{n} \mathds{1}\{c_t \neq \rho\, c_{t-1}\}.
\end{equation}
It is also possible to extend the model to enforce positive spikes, that is $s_t>0$ \cite[]{jewell2018exact,jewell2020fast}, but we do not consider this extension.

The above minimisation problem (\ref{eq:l0-spike}) leads to the  following segment cost
\begin{equation}\label{eq:decay-cost}
  \Cost(\yab{a}{b}) = \min_{c}\sum_{k=a}^{b}\big(y_k - c\,\rho^{\,k-a}\big)^2
  = \sum_{k=a}^b y_k^2 - \frac{B_{a,b}^2}{A_{a,b}}, \qquad
  A_{a,b} = \sum_{k=a}^{b}\rho^{\,2(k-a)}, \quad B_{a,b} = \sum_{k=a}^{b} y_k\,\rho^{\,k-a},
\end{equation}
with fitted start value $\hat c = B_{a,b}/A_{a,b}$. Multiplied by two, \eqref{eq:l0-spike} is the penalised problem \eqref{eq:penalised} with this cost and $\beta = 2\lambda$. The first term of \eqref{eq:decay-cost} sums to $\sum_t y_t^2$ over any segmentation, so the recursion only needs $-B^2/A$. 

Under this parametrisation of the model it is not immediately obvious that the cost equation \eqref{eq:segcost} applies. Indeed, the cost involves the position of the left change, because $c$ is chosen to be the value at the beginning of the segment. Yet, as the following proposition shows, it does.

\begin{proposition}\label{prop:scaled}
    Lemma \ref{lemma:pischagina} applies to the exponential decay model for a weighted hull problem with points of the form:  
    $(A_{\taustartau+1, t}, B_{\taustartau+1, t}).$ 
\end{proposition}

{\bf Proof:}
An equivalent parametrisation of the model is to consider $c$ to be the value of the signal if the segment would be extended to time $0$. The cost then writes as
\begin{equation*}
\Cost(\yab{a}{b}) = \min_{c}\sum_{k=a}^{b}\big(y_k - c\,\rho^{\,k}\big)^2 = \min_{c}\sum_{k=a}^{b} \rho^{2k} \big(y_k/\rho^k - c\big)^2,
\end{equation*}
and we recover a weighted version of \eqref{eq:segcost} and the geometrical pruning of FOCuS \cite[]{romano2023focus,pishchagina2026online} applies, albeit on a modified hull with points of the form  $(\sum_{k=\tau^*_\tau+1}^t \rho^{2(k-\tau^*_\tau-1)}, \sum_{k=\tau^*_\tau+1}^t y_k \rho^{k-\tau^*_\tau-1}).$ Using the notation of equation \eqref{eq:decay-cost} this is 
$(A_{\taustartau+1, t}, B_{\taustartau+1, t}).$  

\hfill $\Box$

\subsubsection{Implementation}
In practice, implementing this decay model requires a slight modification to the OP, PELT, and \texttt{papillon} code to avoid numerical instabilities.

Computing $A_{a,b}$ and $B_{a,b}$ from prefix sums of $y_k\rho^k$ and
$\rho^{2k}$ would require the powers $\rho^k$ for $k$ up to $n$, which
underflow on long signals (for instance $\rho^{2n}$ is below the smallest
double-precision number as soon as $n > 1.8\times 10^5$ for $\rho = 0.998$).
We avoid this by parametrising each segment by its start value, as in
\eqref{eq:decay-cost}, and by computing in $O(n)$ the backward filters
\[
  E^A_k = 1 + \rho^2 E^A_{k+1}, \qquad
  E^B_k = y_{k+1} + \rho\, E^B_{k+1}, \qquad
  E^A_n = E^B_n = 0 .
\]
The sums of \eqref{eq:decay-cost} for the segment $y_{\tau+1:t}$, of length
$L = t-\tau$, are then obtained in $O(1)$ as
\[
  A_{\tau+1,t} = E^A_\tau - \rho^{2L} E^A_t, \qquad
  B_{\tau+1,t} = E^B_\tau - \rho^{L} E^B_t ,
\]
and the cost of the segment is $-B_{\tau+1,t}^2/A_{\tau+1,t}$. All weights
involved are at most one and $E^A_k \le 1/(1-\rho^2)$, so neither underflow
nor overflow occurs; powers $\rho^L$ below $10^{-290}$ are set to zero, which
changes the sums by a negligible amount.

For the pruning, the means compared at a candidate $\tau$ are expressed on
the scale of the signal at time $\tau$. A segment $y_{k+1:\tau}$ ending at
$\tau$ contributes its fitted end value,
$\bigl(B_{k+1,\tau}/A_{k+1,\tau}\bigr)\rho^{\tau-k-1}$, to the bounds
$m^-_\tau$ and $m^+_\tau$, and the forward segment $y_{\tau+1:t}$ contributes
its fitted start value divided by $\rho$,
$f = \bigl(B_{\tau+1,t}/A_{\tau+1,t}\bigr)/\rho$. This is the weighted hull of
Proposition~\ref{prop:scaled}, rescaled by $\rho^{-\tau}$; for $\rho = 1$ both
quantities reduce to the ordinary segment mean.

% ---------------------------------------------------------------------
\subsection{Collective and point anomalies: the CAPA model}\label{sec:capa}
% ---------------------------------------------------------------------

We now extend  \texttt{papillon} to deal with temporal anomalies. 
CAPA \citep{fisch2022capa} assumes that the data follow a typical distribution with a known parameter $\mu_0$, except in \emph{collective anomalies}, segments of at least $\ell$ points with their own parameter, and \emph{point anomalies}, single points with their own parameter. 
As before, we will use $\gamma(y,\mu)$ to give the loss for observation $y$ if it is in a region of data with parameter $\mu$. For non-anomalous $y$ the loss will be $\gamma(y,\mu_0)$. A collective anomaly corresponds to a segment with a different parameter $\mu\neq \mu_0$, and, as before, the cost associated with it is denoted $\Cost$ and defined by \eqref{eq:segcost}. For CAPA we have two penalties: $\beta$ per collective anomaly and $\beta'$ per point anomaly. The optimal cost $F(t)$ of $\yab{1}{t}$ satisfies, with $F(0)=0$,
\begin{equation}\label{eq:capa}
  F(t) = \min\Big\{
  F(t-1) + \gamma(y_t,\mu_0),\;\;
  F(t-1) + \Cost(\yab{t}{t}) + 
  \beta',\;\;
  \min_{0\le\tau\le t-\ell}\big[F(\tau) + \Cost(\yab{\tau+1}{t}) + \beta\big]
  \Big\}.
\end{equation}
The three possibilities display the cost of (i) fitting $y_t$ with a default behaviour, (ii) a point anomaly, or finally (iii) a collective anomaly $\yab{\tau+1}{t}$. With the Gaussian loss, this is exactly the change-in-mean model of \cite{fisch2022capa}, who show that it is possible to solve \eqref{eq:capa} via a dynamic program, with PELT pruning to speed up the computation on the third branch of \eqref{eq:capa} (the optimisation over $\tau$). However, as in PELT, when there are few anomalies, it is not possible to prune, and hence the cost can reach quadratic complexity.

To speed up calculations, we aim to prune the set of changepoints $\tau$ considered in the collective anomaly case using the \texttt{papillon} pruning rule. 
To this end, we need to properly define the notion of a penultimate change $\taustartau.$ For the CAPA model, there are three scenarios to consider, matching the cases of equation \eqref{eq:capa}:
\begin{description}
    \item[i] $F(\tau)$ is obtained fitting $y_\tau$ with the default behaviour. In that case, there might have been a segment of points fitted with the default behaviour, and we recover the beginning of this segment $\taustartau$ as 
    $$
    \taustartau = \min \{\tau' < \tau, \ \text{such that} \ F(\tau') + \sum_{t=\tau'+1}^\tau \gamma(y_t, \mu_0) = F(\tau) \}.
    $$
    \item[ii] $F(\tau)$ is obtained fitting $y_\tau$ as a point anomaly. In that case $\taustartau = \tau-1.$
    \item[iii] $F(\tau)$ is obtained with collective anomaly. In that case, $\taustartau$ is defined as 
    $$\taustartau = \arg \min_{0\le\tau'\le \tau-\ell}\big[F(\tau') + \Cost(\yab{\tau'+1}{\tau}) + \beta\big].$$
\end{description}

The following proposition states that \texttt{papillon} pruning applies assuming the penultimate changepoint $\tau^*_\tau$ corresponds to a default behaviour (i) or collective anomaly change (iii).

\begin{proposition}
In the collective anomaly case of the CAPA recursion \eqref{eq:capa}: 
 $\min_{0\le\tau\le t-\ell}\big[F(\tau) + \Cost(\yab{\tau+1}{t}) + \beta\big]$ a change $\tau$ can be pruned with the \texttt{papillon} rule if the segment $\taustartau+1:\tau$ is a default behaviour (i) or collective anomaly (iii) segment.
\end{proposition}

{\bf Proof:}
In both cases, the proof of \cite{pishchagina2026online} applies, considering either a fixed pre-change parameter (for the default behaviour) or a free pre-change parameter (for the collective anomaly case).
\hfill $\Box$

We implemented the resulting algorithm for the exponential-family losses, and we call this procedure \emph{aglais} (a genus of butterflies commonly known as tortoiseshells). Note that if $\tau^*_\tau+1:\tau$ corresponds to a stretch of point anomalies, then \texttt{papillon} does not apply and $\tau$ can only be pruned using the PELT rule.

\section{Real-World Applications}\GR{\label{sec:application}}
We now present three applications demonstrating the utility of
\texttt{papillon}: the first uses the model of Section~\ref{sec:papillon} directly,
and the second and third use the extensions described in Section~\ref{sec:extensions}.

% =====================================================================
\subsection{Epigenetic mark detection}
\label{sec:chipseq}
% =====================================================================

Detecting epigenetic marks along the genome is a common application of multiple changepoint
detection in genomics \citep{pmlr-v37-hocking15}. These marks appear as peaks in ChIP-seq data, counts along the genome whose
variance exceeds their mean. Such over-dispersed counts are commonly modelled with a negative
binomial loss \citep{cleynen2014penalized}. Selecting the number of peaks with a supervised
penalty, rather than a fixed one, recovers these peaks more accurately
\citep{hocking_optimizing_2017, liehrmann_increased_2021}.

Supervised peak detection tunes the penalty on labelled data, and that tuning needs a whole model
path rather than one segmentation. For each profile, the best model at each number of peaks is
scored against the labels, and the penalty with the lowest error is kept
\citep{hocking_optimizing_2017}. The CROCS algorithm recovers that path
\citep{liehrmann_increased_2021}. In a nutshell, it brackets the penalties giving the extreme numbers
of peaks, then splits the interval until every model in between is found.

We ran CROCS (models from $1$ to $9$ peaks) on $2\,730$ profiles of the McGill ChIP-seq benchmark
\citep{hocking_optimizing_2017} with three solvers of the same unconstrained negative binomial model: 
mean-based pruning (\texttt{papillon}), functional pruning (gfpop) and inequality-based pruning (PELT). 
All three are followed by the same post-processing rule, \textit{max jump}, which places the start of 
each peak at its largest up change and its end at its largest down change. \citet{liehrmann_increased_2021}
found this unconstrained approach more accurate on the same benchmark than the up-down constrained model
of \citet{pmlr-v37-hocking15}. Over the whole benchmark, \texttt{papillon} cut the total runtime 
$11$-fold against functional pruning and $205$-fold against inequality-based pruning, from $2.4$ and 
$44.6$~hours to $13$~minutes.

\begin{figure}[ht]
\centering
\includegraphics[width=0.95\linewidth]{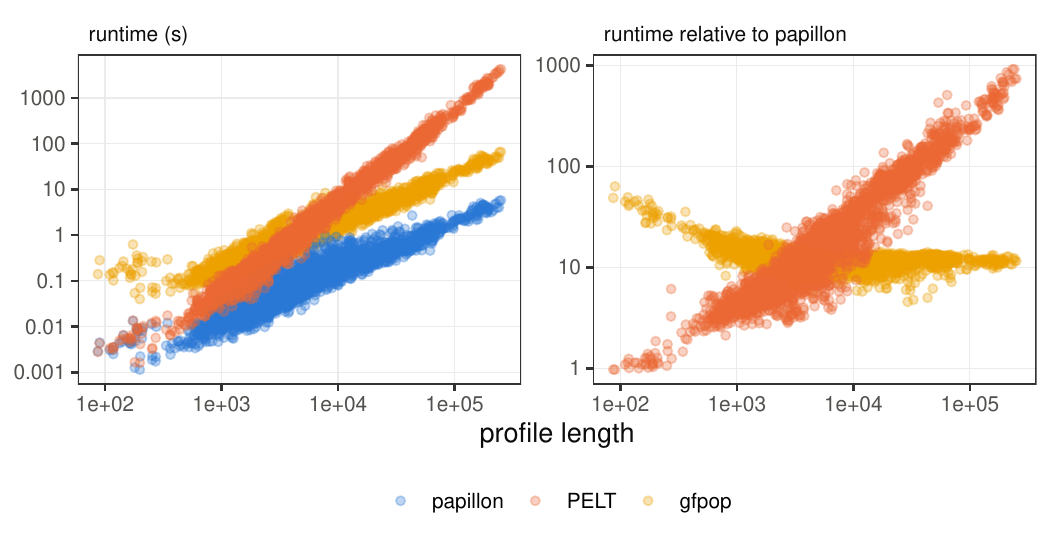}
\caption{Runtime of each CROCS model path against profile length, log-log, for three
pruning strategies: mean-based (\texttt{papillon}), inequality-based (PELT) and functional (gfpop).
Data are $2\,730$ ChIP-seq profiles of the McGill benchmark \citep{hocking_optimizing_2017},
segmented with the unconstrained negative binomial model, peaks read with the \textit{max jump} rule. 
Left: runtime in seconds. Right: runtime divided by \texttt{papillon}'s on the same profile. PELT 
starts on a par with \texttt{papillon} and loses two orders of magnitude on the longest profiles, while 
gfpop keeps a roughly constant factor of eleven.}
\label{fig:application}
\end{figure}

Figure~\ref{fig:application} shows the runtime of each path. Against inequality-based pruning,
\texttt{papillon} is on a par on the shortest profiles and two orders of magnitude ahead on the longest,
while against functional pruning it holds a roughly constant factor of eleven.

% =====================================================================
\subsection{Spike inference on calcium imaging data}
\label{sec:calcium}
% =====================================================================

Calcium imaging is of great importance to neuroscience, as it records the activity of many neurons simultaneously. Each time a neuron fires, calcium floods into the cell and the fluorescence of a calcium indicator jumps, then decays slowly as the calcium is cleared. The recorded trace is thus a noisy and blurred version of the spike train, and identifying the exact moment at which a neuron fires is non-trivial. \citet{jewell2018exact} and \citet{jewell2020fast} cast spike inference as a changepoint
problem: an $\ell_0$-penalised change in mean with exponential decay, solved exactly by functional pruning in the package \texttt{FastLZeroSpikeInference}. Papillon solves the same problem (Section~\ref{sec:decay}), so we replicated their application with the two
methods side by side.

\begin{figure}[ht]
\centering
\color{grpurple}
\includegraphics[width=\textwidth]{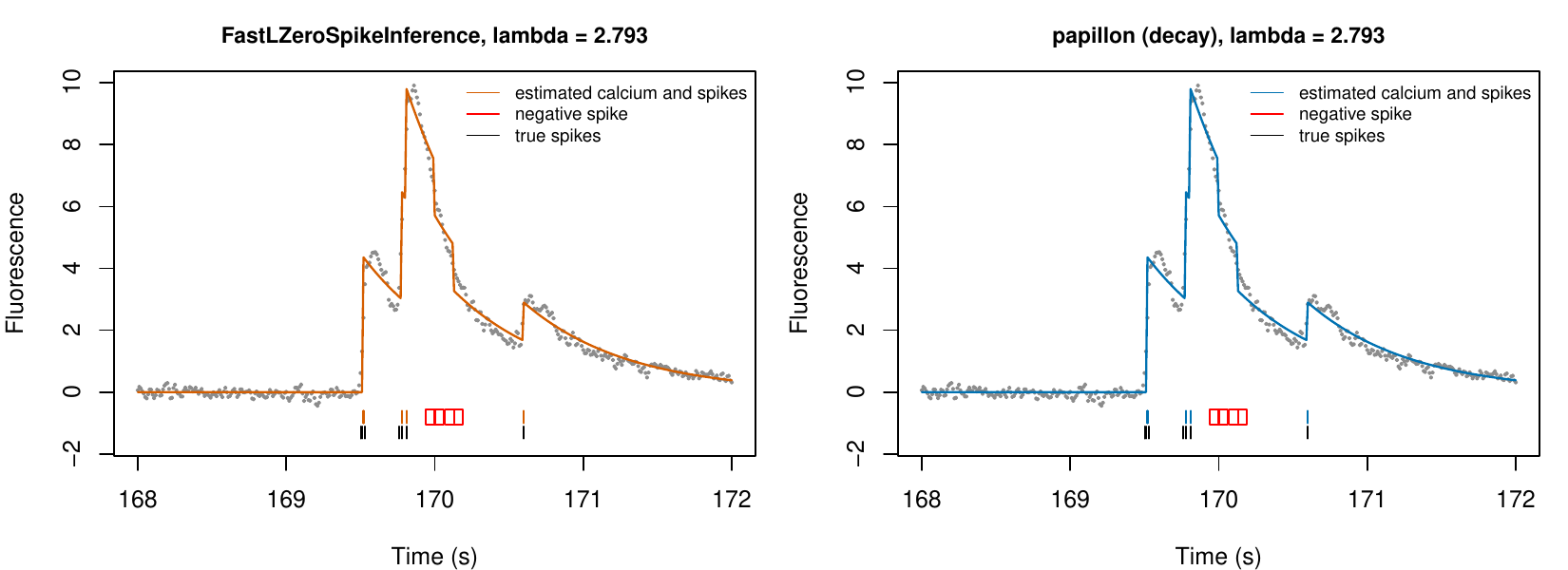}
\caption{Spike inference on the spikefinder recording of \citet{chen2013gcamp6}
(cell~13, GCaMP6f), between $168$ and $172$~s. Grey: fluorescence. Lines: estimated calcium; ticks below: estimated spikes (coloured), true spikes (black), negative spikes boxed in red. Left: functional pruning (\texttt{FastLZeroSpikeInference}); right: \texttt{papillon} with decay $\rho = 0.986$. Both use $\lambda = 2.79$, which gives the true number of spikes ($162$) on the first $200$~s, and return the same spikes and calcium.}
\label{fig:calcium-window}
\end{figure}

As in \citet{jewell2020fast}, we used the GCaMP6f recording of cell~13 of
\citet{chen2013gcamp6}, from the spikefinder benchmark \citep{berens2018spikefinder}. We kept the first $200$~s at $100$~Hz, with $0$--$100$~s for training ($75$ true spikes) and $100$--$200$~s for testing ($87$ true spikes), and set the decay to $\rho = 0.986$. Both methods solve the unconstrained problem \eqref{eq:l0-spike}. They returned exactly the same spikes at each of the $60$ values of
$\lambda$ we tried on the training set, from $0.1$ to $50$, and hence the same tuning parameter and the same test-set spikes whichever spike-train distance selected it.
Figure~\ref{fig:calcium-window} shows the two reconstructions on a short window, with $\lambda$ set so that both find the true number of spikes, $162$, over the $200$~s: they coincide. For this identical output, \texttt{papillon} solved the whole training path of $60$ problems in $0.15$~s, against $2.23$~s for functional pruning based on the envelope of the full function.

\begin{figure}[ht]
\centering
\color{grpurple}
\includegraphics[width=\textwidth]{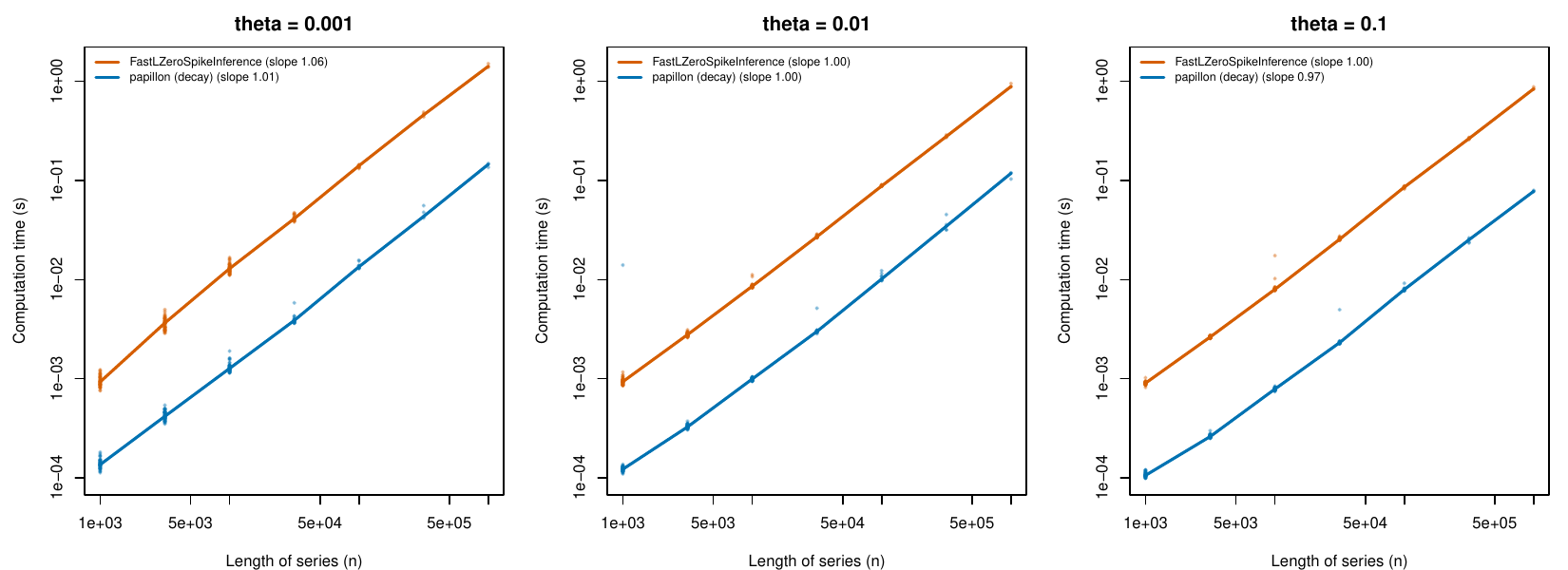}
\caption{Computation time of the $\ell_0$ spike inference problem \eqref{eq:l0-spike}
against the length of the trace, log-log, on traces simulated from the model
\eqref{eq:ar1-calcium} of \citet{jewell2020fast} ($\rho = 0.998$, noise standard deviation
$0.15$, $\lambda = 1$), one panel per spike rate $\theta$. Points: single runs; lines:
medians. Functional pruning (\texttt{FastLZeroSpikeInference}, orange) and \texttt{papillon}
(blue) return the same spikes in every run; both scale linearly and \texttt{papillon} is $6.6$ to
$11$ times faster. Single thread of an Intel i7-1370P laptop.}
\label{fig:calcium-timing}
\end{figure}

To compare the two methods on longer traces, we repeated the timing study of
\citet{jewell2020fast}: traces simulated from \eqref{eq:ar1-calcium} with $\rho = 0.998$, noise standard deviation $0.15$, Poisson spikes with rate $\theta \in \{0.001, 0.01,0.1\}$, $n$ from $10^3$ to $10^6$, and $\lambda=1$. The estimated spikes were identical in every run. Figure~\ref{fig:calcium-timing} shows that both methods scale linearly, and that \texttt{papillon} is between $6.6$ and $11$ times faster at every length and spike rate. At $n=10^6$ it takes $0.08$ to $0.15$~s, against $0.86$ to $1.42$~s, while keeping between $6$ and
$16$ candidates.

We attribute the constant-factor difference between \texttt{FastLZeroSpikeInference} and \texttt{papillon} to the price of functional pruning: to compute the full envelope of the functional cost $F(t)$, \texttt{FastLZeroSpikeInference} at each step updates a piecewise quadratic function and finds its intersections, whereas \texttt{papillon} makes two comparisons per candidate.

% =====================================================================
\subsection{Exoplanet detection in Kepler light curves}
\label{sec:kepler}
% =====================================================================

The aim of the Kepler mission \citep{borucki2010kepler} was to search the light curves of stars to find exoplanets. When a planet transits its star, it dims the star's light for a few hours once per orbital period. \citet{fisch2022capa} suggested that it is possible to employ CAPA to analyse these data in search of drops in the light source of these stars, and we therefore replicated their analysis with aglais from Section~\ref{sec:capa}, comparing the two methodologies. 

As in the original study, each light curve is folded at a trial period $P$ and averaged into bins of one Kepler cadence (about $29.4$ minutes). If the trial period matches a planet's orbital period, or a fraction of it, transits accumulate in the same bins, producing a collective anomaly in the mean luminosity. We repeated the scan using CAPA from the R package \texttt{anomaly} (version 4.3.3) and \texttt{papillon}, with the same parameters, on the seven light curves distributed with versions of the package up to 4.0.2, over periods from $1$ to $200$ days in steps of $0.01$. Both methods return the same segmentations, except for $47$ cases where the optimal segmentation starts with a point anomaly at the first bin. The authors observed that this discrepancy is possibly due to a bug in \texttt{anomaly}'s implementation of CAPA, whose backtracking stops before $t=1$ and therefore never reports an anomaly starting at the first observation, whereas \texttt{papillon} returns the optimal partition.

\begin{figure}[ht]
\centering
\includegraphics[width=\textwidth]{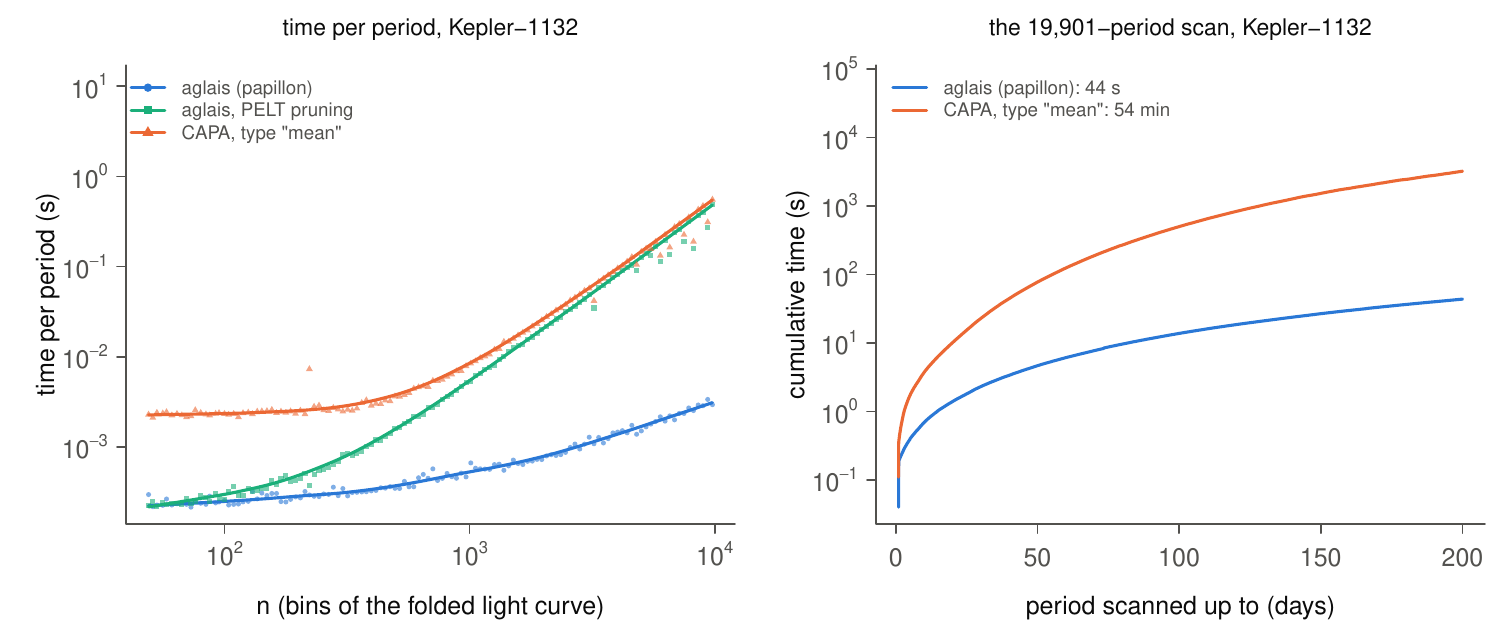}
\caption{Run times of the Kepler scan. Left: time per folded series against its number of bins, on a log-log scale, for $120$ periods of Kepler-1132 (fastest of three runs), comparing aglais (\texttt{papillon}), the same code using PELT pruning only (to isolate pruning performance and remove implementation overheads), and CAPA from the R package \texttt{anomaly} (change-in-mean model). Lines are smoothed medians. Right: cumulative time for the scan of the $19\,901$ periods of Kepler-1132. Aglais and CAPA return the same anomalies, apart from the noted boundary cases.}
\label{fig:kepler-timing}
\end{figure}

The main difference is computational cost (Figure~\ref{fig:kepler-timing}). The full scan takes $5.0$ minutes with aglais (\texttt{papillon}), compared with $5.1$ hours with CAPA, a speed-up of roughly $60\times$. To separate the cost of pruning from other implementation overheads, we also ran the same code as \texttt{papillon} with PELT pruning only, as used in the \texttt{anomaly} package. This provides a direct comparison of the pruning strategies and an additional check of the optimal cost, given the discrepancy in \texttt{anomaly}'s CAPA output segmentations: on the $47$ series above, OP and PELT pruning return the same segmentation as aglais (\texttt{papillon}). The comparison between the two pruning strategies is the fair one, as both run in the same code. Above $8\,000$ bins, aglais is $126\times$ faster than our PELT-only version ($2.9$ against $367$~ms per series), while our PELT-only version is only about $1.2\times$ faster than the \texttt{anomaly} implementation ($429$ms), so that aglais (\texttt{papillon}) is $147\times$ faster than the latter: nearly all the gain comes from the pruning. 
It is largest on the folded series with no anomaly ($87\%$ of the series, accounting for $89\%$ of CAPA's run time), for instance Kepler-1132 folded at $150.21$ days. 
On these, PELT pruning keeps almost every candidate and its cost grows roughly quadratically with the number of bins, whereas aglais keeps about $20$ candidates.

% =====================================================================
\section{Discussion}\label{sec:discussion}
% =====================================================================

We presented \texttt{papillon}, which is an exact pruning rule for optimal partitioning. It has the simplicity of PELT but has a much more efficient pruning mechanism. This means that it can be orders of magnitude faster than PELT when there are few changes, and it is faster than or similar in speed to FPOP and DUST. Importantly, \texttt{papillon} is simpler than FPOP or DUST. Implementing it for another cost (for which Lemma \ref{lemma:pischagina} holds)  only requires defining a function minimising the cost per segment (which all algorithms have to provide) whereas,  for example, for DUST the dual function and its domain have to be derived with care for each new cost.

The \texttt{papillon} rule relies on the cost of a segment depending on the data only through its sums 
so that a candidate can be summarised by an interval of means. For example, the biweight or $\ell_1$ losses used for
robustness to outliers \citep{fearnhead2019outliers}, do not have this property, and the argument does not carry over directly. 

\section{AI credits}
Claude Opus 5.5 (Anthropic) was used to package the C code as R and Python packages, to improve the reproducibility of the simulations and applications, including generating code for plots and generating summaries, and to improve and proofread the text and proofs.

\bibliography{main}

\pagebreak
\appendix
\setcounter{page}{1}
\begin{center}
{\bf Supplementary Material for `Papillon: pruning dynamic programming for univariate changepoint detection by comparing means'}\\ Gaetano Romano, Arnaud Liehrmann, Paul Fearnhead and Guillem Rigaill
\end{center}

\section{PELT pruning with a regularisation term}\label{app:pelt-reg}

With $\Omega \not\equiv 0$, the inequality
$\mathcal C(y_{a:b}) + \mathcal C(y_{b+1:c}) \le \mathcal C(y_{a:c})$ used by
PELT may fail, because splitting a segment adds one more term $\Omega$. A valid
rule is obtained by comparing, for the candidate $\tau$, the \emph{unregularised}
cost of its last segment. Define
\[
  \tilde{\mathcal C}(y_{a:b}) = \min_\mu \sum_{s=a}^{b} \gamma(y_s, \mu),
\]
the cost \eqref{eq:segcost} without the term $\Omega$.

\begin{proposition}\label{prop:pelt-reg}
For any prior term $\Omega$ (valid without equation \eqref{eq:beta-omega}), if at time $t$
\begin{equation}\label{eq:pelt-reg}
  F(\tau) + \tilde{\mathcal C}(y_{\tau+1:t}) > F(t),
\end{equation}
then $\tau$ is not the optimal last change for any $T > t$.
\end{proposition}

\begin{proof}
Fix $T > t$ and let $\hat\mu$ attain the minimum in $\mathcal C(y_{\tau+1:T})$.
Splitting the sum at $t$ and assigning $\Omega(\hat\mu)$ to the second part,
\[
  \mathcal C(y_{\tau+1:T})
  = \sum_{s=\tau+1}^{t} \gamma(y_s, \hat\mu)
    + \Bigl\{ \sum_{s=t+1}^{T} \gamma(y_s, \hat\mu) + \Omega(\hat\mu) \Bigr\}
  \ge \tilde{\mathcal C}(y_{\tau+1:t}) + \mathcal C(y_{t+1:T}).
\]
Hence, using \eqref{eq:pelt-reg},
\[
  F(\tau) + \beta + \mathcal C(y_{\tau+1:T})
  \ge F(\tau) + \tilde{\mathcal C}(y_{\tau+1:t}) + \beta + \mathcal C(y_{t+1:T})
  > F(t) + \beta + \mathcal C(y_{t+1:T}),
\]
so a last change at $t$ is strictly better than a last change at $\tau$ at
time $T$.
\end{proof}

Note that the regularisation term of the last segment is counted once, on the side of
the more recent candidate $t$, and it does not need to be bounded.
When $\Omega \equiv 0$, $\tilde{\mathcal C} = \mathcal C$ and
\eqref{eq:pelt-reg} is the usual PELT condition \eqref{eq:pelt}. When
$\Omega \ge 0$, $\tilde{\mathcal C} \le \mathcal C$, so this rule prunes
slightly less than the (then invalid) plain PELT rule. It costs one extra
evaluation of $\tilde{\mathcal C}$ per candidate, which is $O(1)$ with
cumulative sums.

\section{Proof of Lemma~\ref{lemma:pischagina}}\label{app:proof-lemma1}

We use the setting of Section~\ref{sec:papillon}: $S_0 = 0$, $S_k = \sum_{t=1}^k y_t$,
$P_k = (k, S_k)$ for $k = 0, \dots, n$, and costs of the form \eqref{eq:segcost}. We prove Lemma~\ref{lemma:pischagina}.

\begin{proof}
For $\tau \in \{0, \dots, n\}$ and parameters $\mu_1, \mu_2$, let
$Q_\tau(\mu_1, \mu_2)$ be the cost of a change at $\tau$ with fixed parameters, where an empty segment contributes only its term
$\Omega(\mu_i)$. Writing $\theta_i = \theta(\mu_i)$ and $A_i = A(\theta_i)$,
\[
  Q_\tau(\mu_1, \mu_2)
  = \tau A_1 - \theta_1 S_\tau + (n - \tau) A_2 - \theta_2 (S_n - S_\tau)
    + \Omega(\mu_1) + \Omega(\mu_2),
\]
and, by the convention $\mathcal C(y_{1:0}) = \mathcal C(y_{n+1:n}) =
\min_\mu \Omega(\mu)$,
\[
  \mathcal C(y_{1:\tau}) + \mathcal C(y_{\tau+1:n})
  = \min_{\mu_1, \mu_2} Q_\tau(\mu_1, \mu_2)
  \qquad \text{for all } \tau \in \{0, \dots, n\}.
\]

\emph{Step 1: reduction to a scalar product.} For fixed $(\mu_1, \mu_2)$,
subtracting $Q_0(\mu_1, \mu_2)$, which does not depend on $\tau$, does not change
which $\tau$ minimises $Q_\tau(\mu_1, \mu_2)$, and
\[
  Q_\tau(\mu_1, \mu_2) - Q_0(\mu_1, \mu_2)
  = \tau (A_1 - A_2) - (\theta_1 - \theta_2) S_\tau
  = \langle P_\tau, v \rangle,
  \qquad v = (A_1 - A_2,\; \theta_2 - \theta_1).
\]
The terms in $\Omega$ cancel, so this holds whatever the prior.

\emph{Step 2: a point strictly inside the hull is beaten for $v \neq 0$.}
Let $P_\tau$ lie strictly inside the convex hull $H$ of $\{P_0, \dots, P_n\}$ and
let $v \neq 0$. For $\varepsilon > 0$ small enough, the point
$P = P_\tau - \varepsilon\, v / \lVert v \rVert$ lies in $H$, so it is a convex
combination $P = \sum_j \lambda_j P_j$, and
\[
  \min_{j} \langle P_j, v \rangle
  \le \sum_j \lambda_j \langle P_j, v \rangle
  = \langle P_\tau, v \rangle - \varepsilon \lVert v \rVert
  < \langle P_\tau, v \rangle .
\]
Hence there is $j \neq \tau$ with $Q_j(\mu_1, \mu_2) < Q_\tau(\mu_1, \mu_2)$.

\emph{Step 3: conclusion.} Let $(\hat\mu_1, \hat\mu_2)$ attain
$\min_{\mu_1, \mu_2} Q_\tau(\mu_1, \mu_2) = \mathcal C(y_{1:\tau}) +
\mathcal C(y_{\tau+1:n})$, and let $\hat v$ be the corresponding vector.
If $\hat v \neq 0$, Step~2 gives $j \neq \tau$ with
\[
  \mathcal C(y_{1:j}) + \mathcal C(y_{j+1:n})
  \le Q_j(\hat\mu_1, \hat\mu_2)
  < Q_\tau(\hat\mu_1, \hat\mu_2)
  = \mathcal C(y_{1:\tau}) + \mathcal C(y_{\tau+1:n}),
\]
and we take $\tau' = j$. 

If $\hat v = 0$, then $\theta(\hat\mu_1) =
\theta(\hat\mu_2)$ and, by Step~1, $Q_\tau(\hat\mu_1, \hat\mu_2) =
Q_0(\hat\mu_1, \hat\mu_2)$, so
\[
  \mathcal C(y_{1:0}) + \mathcal C(y_{1:n})
  \le Q_0(\hat\mu_1, \hat\mu_2)
  = \mathcal C(y_{1:\tau}) + \mathcal C(y_{\tau+1:n}),
\]
and we take $\tau' = 0$.
\end{proof}

\Added{
\subsection{Weighted losses}
The proof carries over unchanged when observation $t$ has a weight $w_t > 0$,
that is, when the loss of a segment is $\sum_{t=a}^{b} w_t\,\gamma(y_t, \mu)$.
Writing $W_k = \sum_{t=1}^{k} w_t$ and $S^w_k = \sum_{t=1}^{k} w_t y_t$, with
$W_0 = S^w_0 = 0$, the cost of a change at $\tau$ with fixed parameters becomes
\[
  Q_\tau(\mu_1, \mu_2) = W_\tau A_1 - \theta_1 S^w_\tau
    + (W_n - W_\tau) A_2 - \theta_2 (S^w_n - S^w_\tau)
    + \Omega(\mu_1) + \Omega(\mu_2),
\]
so Step~1 gives $Q_\tau - Q_0 = \langle P^w_\tau, v \rangle$ with the weighted
points $P^w_k = (W_k, S^w_k)$, and Steps~2 and~3 apply verbatim. Lemma~1, and
hence Theorems~1 and~2, therefore hold with $P_k$ replaced by $P^w_k$: the
cumulative-sum path is drawn against the cumulative weight instead of the
number of observations, and the means compared by \texttt{papillon} are the
weighted means $(S^w_b - S^w_{a-1})/(W_b - W_{a-1})$. Positive weights make
$W_k$ strictly increasing, so the points $P^w_k$ keep distinct abscissae, as
the chord argument of Theorem~2 requires. The exponential decay model of
Proposition~1 is an instance of this weighted setting.
}

\section{Proof of Theorem \ref{thm:pruning}}\label{app:thm1}
First note that if $P_\tau$ is strictly inside the hull of $\{P_{\taustartau },\ldots,P_{t}\}$ it is strictly inside the hull of $\{P_{\taustartau},\ldots,P_{t+h}\}$ for any $h\geq0.$ This is because we are only including more points. Lemma~\ref{lemma:pischagina} applies to $\yab{\taustartau+1}{t+h}$ and as $P_\tau$ is strictly inside the hull there is a $\tau' \neq \tau$ between $\taustartau$ and $t+h$ such that
    $$\Cost(\yab{\taustartau+1}{\tau'}) + \Cost(\yab{\tau'+1}{t+h}) \leq  \Cost(\yab{\taustartau+1}{\tau}) + \Cost(\yab{\tau+1}{t+h}).$$ Hence we have
    \begin{eqnarray*}
        F(\taustartau) + \Cost(\yab{\taustartau+1}{\tau'}) + \Cost(\yab{\tau'+1}{t+h}) + \beta & \leq & F(\taustartau) + \Cost(\yab{\taustartau+1}{\tau}) + \Cost(\yab{\tau+1}{t+h}) + \beta \\
        & \leq & F(\tau) + \Cost(\yab{\tau+1}{t+h}),
    \end{eqnarray*}
    where we get the second line by the definition of $\taustartau.$ 
If $\tau' \notin \{\taustartau, t+h\}$ the first inequality is strict. Adding $\beta$ to both sides, the left-hand side is the cost of the segmentation of $y_{1:t+h}$ made of an optimal segmentation of
$y_{1:\tau^*_\tau}$ followed by changes at $\tau^*_\tau$ and $\tau'$,
and the right-hand side is the best cost with a last change at $\tau$.
Hence, there is always a segmentation with a strictly better cost than the best cost obtained with a last change at $\tau.$

If $\tau' \in \{\taustartau, t+h\}$ (the edge case of Lemma \ref{lemma:pischagina}), the first inequality may be an equality; the segmentation then has a single change at $\taustartau$, and since $\beta + \min_\mu \Omega(\mu) > 0$ by \eqref{eq:beta-omega} its cost is at most the left-hand side, hence still strictly smaller than the cost with last change $\tau$, by at least $\beta + \min_\mu \Omega(\mu).$
 \hfill $\Box$
 
\section{Proof of Theorem \ref{thm:highlow}}\label{app:thm2}

If $\texttt{high}_\tau$ is true at time $t$ then by definition of  $\texttt{high}_\tau$ it means that there is some $\tau'$ and $\tau''$ such that 
$\taustartau \leq \tau' < \tau < \tau'' \leq t$ such that  $\bary{\tau'+1}{\tau} > \bary{\tau+1}{\tau''}$ and hence $P_{\tau}$ is not on the lower-hull.

Similarly, if $\texttt{low}_\tau$ is true, then $P_{\tau}$ is not on the upper-hull. And therefore if both $\texttt{high}_\tau$  and $\texttt{low}_\tau$ are true then $P_{\tau}$ is strictly inside the hull of $\{P_{\taustartau},\ldots,P_{t}\}.$ \hfill $\Box$

\section{Software}\label{app:software}
% =====================================================================

All code is available at \url{https://github.com/guillemr/papillon} in C, with analogous interfaces in R and Python.

OP, PELT and \texttt{papillon} are implemented in the file \texttt{papillon\_generic\_c.c}, with variants enforcing a minimal segment length (\texttt{op\_minl}, \texttt{pelt\_minl}, \texttt{papillon\_minl}) and variants for the change in mean with exponential decay (\texttt{op\_decay}, \texttt{pelt\_decay},
\texttt{papillon\_decay}). Similarly, the CAPA model of Section~\ref{sec:capa}, aglais, is
implemented in \texttt{aglais\_c.c}. 

Both R and Python interfaces share the same C implementation; with entry points in \texttt{papillon\_api.c}. The loss is passed as a function of the segment sufficient statistics, so adding a loss only requires writing its segment cost.

The folders are organised as follows:
\begin{itemize}
    \item papillon\_R\_package: R package bundling the C code described above; 
    \item papillon\_python\_package: Python package, bundling the same C code; 
    \item paper\_replication\_materials: Contains the code to replicate the result of the paper, organised in folders corresponding to each section of this manuscript. Note the studies in this paper use the R package.
\end{itemize}

Packages will be shortly submitted to CRAN and PyPI.

\lstset{basicstyle=\renewcommand{\baselinestretch}{1}\ttfamily\footnotesize, columns=fullflexible, keepspaces=true, breaklines=true}

\subsection{R package}
The R package \texttt{papillon} exports two functions:
\begin{lstlisting}[language=R]
papillon(y, penalty, loss = c("gauss", "poisson", "bernoulli", "gamma", "negbin"),
         method = c("papillon", "pelt", "op"), min_seg_len = 1, decay = 1,
         shape = 1, dispersion = NULL, weights = NULL, keep_candidates = FALSE,
         prior_mean = NULL, prior_weight = 0)
aglais(y, penalty, penalty_point = Inf, baseline = 0,
       loss = c("gauss", "poisson", "bernoulli", "gamma", "negbin"),
       method = c("papillon", "pelt", "op"), min_seg_len = 1, shape = 1,
       dispersion = NULL, weights = NULL)
\end{lstlisting}
The function \texttt{papillon} solves \eqref{eq:penalised} with $\beta = \texttt{penalty}$. The main arguments are:
\begin{itemize}
  \item \texttt{loss}: the loss $\gamma(y,\mu)$ of \eqref{eq:loss}, one of
  \begin{itemize}
    \item \texttt{"gauss"}: a change in mean of Gaussian data with unit variance, $(y-\mu)^2$;
    \item \texttt{"poisson"}: a change in rate of Poisson data, $\mu - y\log\mu$;
    \item \texttt{"bernoulli"}: a change in probability of Bernoulli data, $-y\log\mu - (1-y)\log(1-\mu)$;
    \item \texttt{"gamma"}: a change in mean of gamma data with known shape $k = \texttt{shape}$, $k(\log\mu + y/\mu)$, the exponential loss for $k=1$ (the default);
    \item \texttt{"negbin"}: a change in mean of negative binomial data with known dispersion $\phi = \texttt{dispersion}$, $(y+\phi)\log(\mu+\phi) - y\log\mu$. When \texttt{dispersion} is not given, $\phi$ is estimated as in gfpop and DUST: the average, over windows of 100 observations, of $m^2/(v-m)$, with $m$ and $v$ the mean and variance of the window.
  \end{itemize}
  The Gaussian loss assumes unit variance: the data should first be divided by an estimate of the noise standard deviation, for example \texttt{mad(diff(y)) / sqrt(2)};
  \item \texttt{method}: the pruning, \texttt{"papillon"} (default), \texttt{"pelt"} or \texttt{"op"} (no pruning). The three return the same segmentation and differ only on how much they prune: outside of simulations one would normally leave this to default;
  \item \texttt{min\_seg\_len}: the minimum segment length $\ell$ of Section~\ref{sec:minseglen} (default 1, no constraint);
  \item \texttt{decay}: the decay $\rho \in (0,1]$ of Section~\ref{sec:decay}, for the Gaussian loss and without a minimum segment length. The default, $\rho = 1$, is no decay;
  \item \texttt{weights}: optional positive weights $w_t$, that is, observation $t$ contributes $w_t\,\gamma(y_t,\mu)$ to the cost of its segment;
  \item \texttt{prior\_mean}, \texttt{prior\_weight}: a conjugate prior on the segment parameter, as $n_0 = \texttt{prior\_weight}$ pseudo-observations equal to $\mu_0 = \texttt{prior\_mean}$ in every segment. This is the term $\Omega(\mu) = n_0\{\gamma(\mu_0,\mu) - \min_{\mu'}\gamma(\mu_0,\mu')\}$ of \eqref{eq:segcost}, which shrinks the segment estimates towards $\mu_0$. Note that the same penalty can be used with or without a prior as the minimum is subtracted following the remark after \eqref{eq:beta-omega}. The default, $n_0 = 0$, is no prior. Note that the prior is not available with \texttt{decay}.
\end{itemize}
The function returns an object of class \texttt{"papillon"}, a list with the following components:
\begin{itemize}
  \item \texttt{changepoints}: the changepoints $\tau_1 < \dots < \tau_K$, where $\tau_k$ is the last observation of segment $k$;
  \item \texttt{means}: the estimate of $\mu$ in each of the $K+1$ segments, the minimiser in \eqref{eq:segcost} (with \texttt{decay}, its value at the start of the segment);
  \item \texttt{cost}: the optimal penalised cost $F(n)$;
  \item \texttt{n\_candidates}: the number of candidates still stored at time $n$;
  \item \texttt{candidates}: with \texttt{keep\_candidates = TRUE}, a vector whose $t$-th element is the number of candidates at each time;
  \item \texttt{dispersion}: with the negative binomial loss, the dispersion $\phi$ used, given, or estimated when \texttt{dispersion} is left at its default, \texttt{NULL}.
\end{itemize}

In a similar way, the function \texttt{aglais} solves the CAPA recursion \eqref{eq:capa} of Section~\ref{sec:capa}, with arguments $\beta = \texttt{penalty}$, $\beta' = \texttt{penalty\_point}$ (the default, \texttt{Inf}, allows no point anomaly), $\mu_0 = \texttt{baseline}$ and $\ell = \texttt{min\_seg\_len}$. Its other arguments are those of \texttt{papillon}. It returns the collective anomalies as a data frame \texttt{collective}, with one row (\texttt{start}, \texttt{end}, \texttt{mean}) per anomaly $\yab{\texttt{start}}{\texttt{end}}$, the positions of the point anomalies, \texttt{point}, and \texttt{cost}, \texttt{n\_candidates} and \texttt{dispersion} as above.

For example, for a change in mean, a change in rate with segments of at least 10 observations, and collective and point anomalies:
\begin{lstlisting}[language=R]
R> set.seed(1)
R> y <- c(rnorm(1e5, 0), rnorm(1e5, 1))
R> fit <- papillon(y, penalty = 2 * log(length(y)))
R> fit
papillon: gauss loss, method papillon, n = 200000, penalty = 24.41
1 changepoint: 99997
segment means: -0.002266 1.001022
cost: 200969, candidates kept: 20
R> x <- rpois(2e5, rep(c(2, 3), each = 1e5))
R> papillon(x, penalty = log(length(x)), loss = "poisson",
+    min_seg_len = 10)$changepoints
[1] 100023
R> u <- rnorm(1000); u[301:350] <- u[301:350] + 2; u[700] <- 8
R> aglais(u, penalty = 4 * log(1000), penalty_point = 3 * log(1000),
+    min_seg_len = 10)
aglais: gauss loss, method papillon, n = 1000, baseline = 0,
penalty = 27.63, penalty_point = 20.72
1 collective anomaly
 start end  mean
   300 349 1.893
1 point anomaly: 700
cost: 1065, candidates kept: 11
\end{lstlisting}

\subsection{Python package}
The Python package \texttt{papillon-cpt}, imported as \texttt{papillon\_cpt}, exports the same two functions, with the same arguments and defaults as described above:
\begin{lstlisting}[language=Python]
papillon(y, penalty, loss="gauss", method="papillon", min_seg_len=1, decay=1.0,
         shape=1.0, dispersion=None, weights=None, keep_candidates=False,
         prior_mean=None, prior_weight=0.0)
aglais(y, penalty, penalty_point=numpy.inf, baseline=0.0, loss="gauss",
       method="papillon", min_seg_len=1, shape=1.0, dispersion=None, weights=None)
\end{lstlisting}

The function \texttt{papillon} returns a \texttt{PapillonResult}, with the components of the R list detailed above as attributes and NumPy arrays for \texttt{changepoints}, \texttt{means} and \texttt{candidates}. The changepoints are the same integers as in R: $\tau_k$ is the number of observations before the $k$-th change. Note that with 0-based indexing $\tau_k$ is the index of the first observation of segment $k+1$ (this is different from R but so that \texttt{numpy.split(y, fit.changepoints)} returns the segments). The function \texttt{aglais} returns an \texttt{AglaisResult}, with the collective anomalies in \texttt{collective}, an array with one row (\texttt{start}, \texttt{end}) per anomaly \texttt{y[start:end]}, their estimates in \texttt{collective\_means}, and the 0-based positions of the point anomalies in \texttt{point}. The same R example above reads, in Python (data and results differ as NumPy and R have different RNGs), as:
\begin{lstlisting}[language=Python]
>>> import numpy as np
>>> from papillon_cpt import papillon, aglais
>>> rng = np.random.default_rng(1)
>>> y = np.concatenate([rng.normal(0, 1, 10**5), rng.normal(1, 1, 10**5)])
>>> fit = papillon(y, penalty=2 * np.log(len(y)))
>>> print(fit)
papillon: gauss loss, method papillon, n = 200000, penalty = 24.41
1 changepoint: 100001
segment means: -0.004597 0.9996
cost: 199534, candidates kept: 17
>>> x = rng.poisson(np.repeat([2, 3], 10**5))
>>> papillon(x, penalty=np.log(len(x)), loss="poisson",
...          min_seg_len=10).changepoints
array([99998])
>>> u = rng.normal(size=1000); u[300:350] += 2; u[699] = 8
>>> anom = aglais(u, penalty=4 * np.log(1000), penalty_point=3 * np.log(1000),
...               min_seg_len=10)
>>> anom.collective, anom.point
(array([[300, 350]]), array([699]))
\end{lstlisting}

\end{document}

%% file: preamble_common.tex
\makeatletter
\@ifundefined{ifarxiv}{\newif\ifarxiv\arxivfalse}{}
\@ifundefined{ifdraft}{\newif\ifdraft\draftfalse}{}
\makeatother

\PassOptionsToPackage{unicode}{hyperref}
\PassOptionsToPackage{hyphens}{url}
\PassOptionsToPackage{dvipsnames,svgnames,x11names}{xcolor}
\documentclass[
  12pt]{article}

\usepackage{pgfplots}
\pgfplotsset{compat=1.18}
\usetikzlibrary{arrows.meta, decorations.pathreplacing, patterns.meta}

\usepackage{amsmath,amssymb}
\usepackage{iftex}
\ifPDFTeX
  \usepackage[T1]{fontenc}
  \usepackage[utf8]{inputenc}
  \usepackage{textcomp} % provide euro and other symbols
\else % if luatex or xetex
  \usepackage{unicode-math}
  \defaultfontfeatures{Scale=MatchLowercase}
  \defaultfontfeatures[\rmfamily]{Ligatures=TeX,Scale=1}
\fi
\usepackage{lmodern}
\usepackage{dsfont}
\ifPDFTeX\else
\fi
\IfFileExists{upquote.sty}{\usepackage{upquote}}{}
\IfFileExists{microtype.sty}{% use microtype if available
  \usepackage[]{microtype}
  \UseMicrotypeSet[protrusion]{basicmath} % disable protrusion for tt fonts
}{}
\makeatletter
\@ifundefined{KOMAClassName}{% if non-KOMA class
  \IfFileExists{parskip.sty}{%
    \usepackage{parskip}
  }{% else
    \setlength{\parindent}{0pt}
    \setlength{\parskip}{6pt plus 2pt minus 1pt}}
}{% if KOMA class
  \KOMAoptions{parskip=half}}
\makeatother
\usepackage{xcolor}
\makeatletter
\ifx\paragraph\undefined\else
  \let\oldparagraph\paragraph
  \renewcommand{\paragraph}{
    \@ifstar
      \xxxParagraphStar
      \xxxParagraphNoStar
  }
  \newcommand{\xxxParagraphStar}[1]{\oldparagraph*{#1}\mbox{}}
  \newcommand{\xxxParagraphNoStar}[1]{\oldparagraph{#1}\mbox{}}
\fi
\ifx\subparagraph\undefined\else
  \let\oldsubparagraph\subparagraph
  \renewcommand{\subparagraph}{
    \@ifstar
      \xxxSubParagraphStar
      \xxxSubParagraphNoStar
  }
  \newcommand{\xxxSubParagraphStar}[1]{\oldsubparagraph*{#1}\mbox{}}
  \newcommand{\xxxSubParagraphNoStar}[1]{\oldsubparagraph{#1}\mbox{}}
\fi
\makeatother

\usepackage{longtable,booktabs,array}
\usepackage{calc} % for calculating minipage widths
\usepackage{etoolbox}
\makeatletter
\patchcmd\longtable{\par}{\if@noskipsec\mbox{}\fi\par}{}{}
\makeatother
\IfFileExists{footnotehyper.sty}{\usepackage{footnotehyper}}{\usepackage{footnote}}
\makesavenoteenv{longtable}
\usepackage{graphicx}
\makeatletter
\def\maxwidth{\ifdim\Gin@nat@width>\linewidth\linewidth\else\Gin@nat@width\fi}
\def\maxheight{\ifdim\Gin@nat@height>\textheight\textheight\else\Gin@nat@height\fi}
\makeatother
\setkeys{Gin}{width=\maxwidth,height=\maxheight,keepaspectratio}
\makeatletter
\def\fps@figure{htbp}
\makeatother

\makeatletter
\@ifpackageloaded{caption}{}{\usepackage{caption}}
\AtBeginDocument{%
\ifdefined\contentsname
  \renewcommand*\contentsname{Table of contents}
\else
  \newcommand\contentsname{Table of contents}
\fi
\ifdefined\listfigurename
  \renewcommand*\listfigurename{List of Figures}
\else
  \newcommand\listfigurename{List of Figures}
\fi
\ifdefined\listtablename
  \renewcommand*\listtablename{List of Tables}
\else
  \newcommand\listtablename{List of Tables}
\fi
\ifdefined\figurename
  \renewcommand*\figurename{Figure}
\else
  \newcommand\figurename{Figure}
\fi
\ifdefined\tablename
  \renewcommand*\tablename{Table}
\else
  \newcommand\tablename{Table}
\fi
}
\@ifpackageloaded{float}{}{\usepackage{float}}
\floatstyle{ruled}
\@ifundefined{c@chapter}{\newfloat{codelisting}{h}{lop}}{\newfloat{codelisting}{h}{lop}[chapter]}
\floatname{codelisting}{Listing}

\makeatother
\makeatletter
\@ifpackageloaded{caption}{}{\usepackage{caption}}
\@ifpackageloaded{subcaption}{}{\usepackage{subcaption}}
\makeatother

\ifLuaTeX
  \usepackage{selnolig}  % disable illegal ligatures
\fi
\usepackage[]{natbib}
\usepackage{bookmark}

\IfFileExists{xurl.sty}{\usepackage{xurl}}{} % add URL line breaks if available
\hypersetup{
  pdftitle={Papillon: pruning dynamic programming for univariate changepoint detection by comparing means},
  pdfauthor={Gaetano Romano; Arnaud Liehrmann; Paul Fearnhead; Guillem Rigaill},
  pdfkeywords={Convex hull, Exponential family, Optimal partitioning, Pruning, Spike inference},
  colorlinks=true,
  linkcolor={blue},
  filecolor={Maroon},
  citecolor={Blue},
  urlcolor={Blue}}

\providecommand{\spacingset}[1]{\renewcommand{\baselinestretch}{#1}\small\normalsize}

\usepackage{algorithm}
\usepackage{algpseudocode}

\usepackage{amsthm}
\theoremstyle{definition} % Optional: sets font to upright/Roman text instead of italics

\newtheorem{theorem}{Theorem}
\newtheorem{proposition}{Proposition}
\newtheorem{lemma}{Lemma}

\theoremstyle{definition}

\theoremstyle{remark}

\usepackage{listings}

\definecolor{grpurple}{RGB}{128,0,160}
\ifdraft
  \newcommand\GR[1]{{\color{grpurple}#1}}
  \newcommand\Added[1]{{\color{red}#1}}
  \newenvironment{gredit}{\color{grpurple}}{}
  
  \newenvironment{aledit}{\color{orange}}{}
  \newcommand{\todo}[1]{\textcolor{red}{[TODO: #1]}}
  \newcommand{\note}[1]{\textcolor{blue}{[Note: #1]}}
\else
  \newcommand\GR[1]{#1}
  \newcommand\Added[1]{#1}

  \newcommand{\todo}[1]{}
  \newcommand{\note}[1]{}
\fi

\newcommand{\yab}[2]{y_{#1:#2}}
\newcommand{\bary}[2]{\bar{y}_{#1:#2}}
\newcommand{\Cost}{\mathcal{C}}
\newcommand{\R}{\mathbb{R}}
\newcommand{\figplaceholder}[1]{\fbox{\parbox{0.85\textwidth}{\centering\vspace{2em}\textit{#1}\vspace{2em}}}}
\newcommand{\taustartau}{\tau^*_{\tau}}
\newcommand{\figorplaceholder}[3]{\IfFileExists{#1}{\includegraphics[width=#2]{#1}}{\figplaceholder{#3}}}

%% file: preamble_arxiv.tex
\usepackage[a4paper,margin=2.5cm]{geometry}

\newcommand{\anon}{1}             % authors always shown on arXiv

%% file: preamble_journal.tex
\newcommand{\anon}{1}            % 1 = authors shown, 0 = blind review

%% file: fig_hull.tex
% Needs in the preamble: \usepackage{pgfplots} \pgfplotsset{compat=1.18}
%                        \usetikzlibrary{arrows.meta, decorations.pathreplacing}
% Self-contained: the data are written inline. Include with \input{fig/fig_hull}.
\providecolor{papblue}{RGB}{0,84,147}
\providecolor{prunered}{RGB}{178,34,34}
% The convex hull of the cumulative sums since the parent (30 standard Gaussian
% values after the parent, k = 0 is P_tau*).
\begin{tikzpicture}[font=\small]
  \begin{axis}[
      scale only axis, width=14cm, height=5.4cm,
      axis lines=left, xtick=\empty, ytick=\empty,
      axis line style={line width=0.9pt, -{Latex[length=2.5mm, width=2mm]}},
      xlabel={$k$}, ylabel={$S_k$},
      xlabel style={at={(ticklabel* cs:1)}, anchor=north east},
      ylabel style={at={(ticklabel* cs:1)}, anchor=south east, rotate=-90},
      xmin=-5, xmax=33.5, enlarge y limits=0.12, clip=false]
    \addplot[fill=papblue, fill opacity=0.08, draw=none]
      table[row sep=\\] {k S\\ 0 0\\ 7 3.379606\\ 11 5.276302\\ 28 5.270678\\ 30 2.111278\\ 30 2.111278\\ 3 -1.019015\\ 2 -0.804019\\ 0 0\\} -- cycle;
    \addplot[black!55, line width=0.9pt]
      table[row sep=\\] {k S\\ 0 0\\ 1 0.459535\\ 2 -0.804019\\ 3 -1.019015\\ 4 0.549074\\ 5 0.476179\\ 6 2.394019\\ 7 3.379606\\ 8 2.035821\\ 9 2.317399\\ 10 4.366466\\ 11 5.276302\\ 12 4.615923\\ 13 5.173766\\ 14 2.967629\\ 15 2.737005\\ 16 2.418739\\ 17 1.779986\\ 18 1.405027\\ 19 1.438498\\ 20 2.196132\\ 21 2.729308\\ 22 3.138927\\ 23 3.24796\\ 24 1.741637\\ 25 2.550431\\ 26 3.073983\\ 27 3.632307\\ 28 5.270678\\ 29 3.099087\\ 30 2.111278\\};
    \addplot[only marks, mark=*, mark size=2.2pt,
      mark options={fill=white, draw=black!45, line width=0.8pt}]
      table[row sep=\\] {k S\\ 1 0.459535\\ 4 0.549074\\ 5 0.476179\\ 6 2.394019\\ 8 2.035821\\ 9 2.317399\\ 10 4.366466\\ 12 4.615923\\ 13 5.173766\\ 14 2.967629\\ 15 2.737005\\ 16 2.418739\\ 17 1.779986\\ 18 1.405027\\ 19 1.438498\\ 20 2.196132\\ 21 2.729308\\ 22 3.138927\\ 23 3.24796\\ 24 1.741637\\ 25 2.550431\\ 26 3.073983\\ 27 3.632307\\ 29 3.099087\\};
    \addplot[only marks, mark=*, mark size=2.8pt, papblue]
      table[row sep=\\] {k S\\ 0 0\\ 2 -0.804019\\ 3 -1.019015\\ 7 3.379606\\ 11 5.276302\\ 28 5.270678\\ 30 2.111278\\};
    \node[anchor=east, align=right] at (axis cs:-0.6,0)
      {$P_{\tau^*_{\tau}}$};
    \node[anchor=west, align=left] at (axis cs:30.6,2.111278)
      {$P_t$};
  \end{axis}
\end{tikzpicture}

%% file: fig_butterfly_flags.tex
% Needs in the preamble: \usepackage{pgfplots} \pgfplotsset{compat=1.18}
%                        \usetikzlibrary{arrows.meta, patterns.meta}
% Self-contained, written by make_fig_butterfly_flags.R. Include with \input{fig/fig_butterfly_flags}.
% The butterfly of tau (lines through P_tau with slopes m-_tau, m+_tau), the convex hull of
% the points shown, and the step at which each flag becomes true (rings).
% (a) P_0..P_{tau+1}: low_tau fired at tau+1, P_tau on the hull.
% (b) the same points plus P_{tau+2}: high_tau fires, P_tau is strictly inside, pruned.
\providecolor{papblue}{RGB}{0,84,147}
\providecolor{prunered}{RGB}{178,34,34}
\providecolor{flagcol}{RGB}{213,120,0}
{%
\def\bfTau{8}\def\bfStau{1.7}\def\bfMm{-0.300000}\def\bfMp{0.366667}%
\def\bfXr{11.2}\def\bfXa{11.9}\def\bfYlo{-1.8533}\def\bfYhi{4.8800}%
\def\bfSa{3.2}\def\bfSb{0.8}%
\begin{tikzpicture}[font=\small,
    ptau/.style={anchor=north, yshift=-5pt, inner sep=1pt}]
  \pgfplotsset{
    bf/.style={
      scale only axis, axis on top, width=6.6cm, height=5.4cm,
      axis lines=left, xtick=\empty, ytick=\empty,
      axis line style={line width=0.9pt, -{Latex[length=2.5mm, width=2mm]}},
      xlabel={$k$}, ylabel={$S_k$},
      xlabel style={at={(ticklabel* cs:1)}, anchor=north east},
      ylabel style={at={(ticklabel* cs:1)}, anchor=south east, rotate=-90},
      xmin=-0.6, xmax=\bfXa, ymin=\bfYlo, ymax=\bfYhi, clip=false,
      title style={font=\small\bfseries, align=center}},
    wing/.style={black, line width=1pt, dash pattern=on 4pt off 3pt,
      domain=-0.6:\bfXr, samples=2},
    pth/.style={black!45, line width=0.9pt, mark=*, mark size=1.9pt,
      mark options={black!45}}}
  \begin{axis}[bf, name=bfA, title={(a) At $\tau+1$\\ $P_\tau$ on the hull: kept}]
    \fill[flagcol!22] (\bfTau,\bfStau) -- (\bfXr,{\bfStau+\bfMp*(\bfXr-\bfTau)})
      -- (\bfXr,\bfYhi) -- (\bfTau,\bfYhi) -- cycle;
    \fill[prunered!18] (\bfTau,\bfStau) -- (\bfXr,{\bfStau+\bfMm*(\bfXr-\bfTau)})
      -- (\bfXr,\bfYlo) -- (\bfTau,\bfYlo) -- cycle;
    \fill[flagcol!22] (\bfTau,\bfStau) -- (\bfXr,{\bfStau+\bfMp*(\bfXr-\bfTau)})
      -- (\bfXr,{\bfStau+\bfMm*(\bfXr-\bfTau)}) -- cycle;
    \fill[pattern={Lines[angle=45, distance=5pt, line width=2.5pt]}, pattern color=prunered!30]
      (\bfTau,\bfStau) -- (\bfXr,{\bfStau+\bfMp*(\bfXr-\bfTau)})
      -- (\bfXr,{\bfStau+\bfMm*(\bfXr-\bfTau)}) -- cycle;
    \node[anchor=north east, flagcol!80!black] at (\bfXr,\bfYhi) {$f > m^-_\tau$};
    \node[anchor=south east, prunered] at (\bfXr,\bfYlo) {$f < m^+_\tau$};
    \addplot[fill=papblue, fill opacity=0.08, draw=none]
      table[row sep=\\] {k S\\ 0 0\\ 2 -0.3\\ 5 0.6\\ 8 1.7\\ 9 3.2\\ 1 0.5\\ 0 0\\} -- cycle;
    \addplot[wing] {\bfStau + \bfMm*(x - \bfTau)};
    \addplot[wing] {\bfStau + \bfMp*(x - \bfTau)};
    \addplot[black!55, line width=0.9pt] table[row sep=\\] {k S\\ 0 0\\ 1 0.5\\ 2 -0.3\\ 3 0.4\\ 4 1\\ 5 0.6\\ 6 1.5\\ 7 2\\ 8 1.7\\ 9 3.2\\};
    \addplot[only marks, mark=*, mark size=2.2pt,
      mark options={fill=white, draw=black!45, line width=0.8pt}]
      table[row sep=\\] {k S\\ 3 0.4\\ 4 1\\ 6 1.5\\ 7 2\\};
    \addplot[only marks, mark=*, mark size=2.8pt, papblue]
      table[row sep=\\] {k S\\ 0 0\\ 2 -0.3\\ 5 0.6\\ 9 3.2\\ 1 0.5\\};
    \addplot[only marks, mark=o, mark size=4.6pt, flagcol, line width=1.1pt]
      coordinates {(\bfTau+1,\bfSa)};
    \node[anchor=east, flagcol, xshift=-6pt] at (\bfTau+1,\bfSa)
      {$\mathrm{low}_\tau$};
    \node[anchor=south east] at (\bfXr,{\bfStau+\bfMp*(\bfXr-\bfTau)}) {$m^+_\tau$};
    \node[anchor=north east] at (\bfXr,{\bfStau+\bfMm*(\bfXr-\bfTau)}) {$m^-_\tau$};
    \addplot[only marks, mark=*, mark size=3.4pt, papblue]
      coordinates {(\bfTau,\bfStau)};
    \node[ptau] at (\bfTau,\bfStau) {$P_\tau$};
  \end{axis}
  \begin{axis}[bf, name=bfB, at={(7.4cm,0)}, title={(b) At $\tau+2$\\ $P_\tau$ inside the hull: pruned}]
    \fill[flagcol!22] (\bfTau,\bfStau) -- (\bfXr,{\bfStau+\bfMp*(\bfXr-\bfTau)})
      -- (\bfXr,\bfYhi) -- (\bfTau,\bfYhi) -- cycle;
    \fill[prunered!18] (\bfTau,\bfStau) -- (\bfXr,{\bfStau+\bfMm*(\bfXr-\bfTau)})
      -- (\bfXr,\bfYlo) -- (\bfTau,\bfYlo) -- cycle;
    \fill[flagcol!22] (\bfTau,\bfStau) -- (\bfXr,{\bfStau+\bfMp*(\bfXr-\bfTau)})
      -- (\bfXr,{\bfStau+\bfMm*(\bfXr-\bfTau)}) -- cycle;
    \fill[pattern={Lines[angle=45, distance=5pt, line width=2.5pt]}, pattern color=prunered!30]
      (\bfTau,\bfStau) -- (\bfXr,{\bfStau+\bfMp*(\bfXr-\bfTau)})
      -- (\bfXr,{\bfStau+\bfMm*(\bfXr-\bfTau)}) -- cycle;
    \node[anchor=north east, flagcol!80!black] at (\bfXr,\bfYhi) {$f > m^-_\tau$};
    \node[anchor=south east, prunered] at (\bfXr,\bfYlo) {$f < m^+_\tau$};
    \addplot[fill=papblue, fill opacity=0.08, draw=none]
      table[row sep=\\] {k S\\ 0 0\\ 2 -0.3\\ 10 0.8\\ 9 3.2\\ 1 0.5\\ 0 0\\} -- cycle;
    \addplot[wing] {\bfStau + \bfMm*(x - \bfTau)};
    \addplot[wing] {\bfStau + \bfMp*(x - \bfTau)};
    \addplot[black!55, line width=0.9pt] table[row sep=\\] {k S\\ 0 0\\ 1 0.5\\ 2 -0.3\\ 3 0.4\\ 4 1\\ 5 0.6\\ 6 1.5\\ 7 2\\ 8 1.7\\ 9 3.2\\ 10 0.8\\};
    \addplot[only marks, mark=*, mark size=2.2pt,
      mark options={fill=white, draw=black!45, line width=0.8pt}]
      table[row sep=\\] {k S\\ 3 0.4\\ 4 1\\ 5 0.6\\ 6 1.5\\ 7 2\\};
    \addplot[only marks, mark=*, mark size=2.8pt, papblue]
      table[row sep=\\] {k S\\ 0 0\\ 2 -0.3\\ 10 0.8\\ 9 3.2\\ 1 0.5\\};
    \addplot[only marks, mark=o, mark size=4.6pt, flagcol, line width=1.1pt]
      coordinates {(\bfTau+1,\bfSa)};
    \node[anchor=east, flagcol, xshift=-6pt] at (\bfTau+1,\bfSa)
      {$\mathrm{low}_\tau$};
    \addplot[only marks, mark=o, mark size=4.6pt, prunered, line width=1.1pt]
      coordinates {(10,\bfSb)};
    \node[anchor=north, prunered, inner sep=4pt] at (10,\bfSb) {$\mathrm{high}_\tau$};
    \addplot[only marks, mark=*, mark size=3.4pt, mark options={fill=white, draw=black!45, line width=0.8pt}]
      coordinates {(\bfTau,\bfStau)};
    \node[ptau] at (\bfTau,\bfStau) {$P_\tau$};
  \end{axis}
\end{tikzpicture}%
}%